\documentclass[conference,10pt]{IEEEtran}
\usepackage{epsfig,rotating,setspace,latexsym,amsmath,epsf,amssymb,amsfonts,bm,subfigure,epstopdf,cite,authblk,bbm,mathtools,amsthm,algorithm,color,systeme,mathtools,amsmath,derivative,bigints}
\usepackage[
top=1.86 cm,
bottom = 2.75cm,
left   = 1.6cm,
right  = 1.9cm]{geometry}
\usepackage[utf8]{inputenc}
\usepackage[T1]{fontenc}
\usepackage[thinc]{esdiff}
\usepackage[noend]{algpseudocode}
\theoremstyle{plain}
\newtheorem{theorem}{Theorem}
\newtheorem{lemma}{Lemma}
\newtheorem{corollary}{Corollary}
\newtheorem{proposition}{Proposition}
  
\newtheorem{observation}{Observation}
\newtheorem{remark}{Remark}
\newenvironment{Proof}[1]{\medskip\par\noindent{\bf Proof:\,}\,#1}{{\mbox{\,$\blacksquare$}\par}}

\algrenewcommand\algorithmicforall{\textbf{foreach}}
\algrenewcommand\algorithmicindent{.8em}
\usepackage{tabularx}

\DeclareMathOperator*{\argmin}{arg\,min}

\IEEEoverridecommandlockouts
\allowdisplaybreaks
\newcommand{\ReviewOldLabel}[1]{}
\begin{document}

\title{Information Freshness With Energy Harvesting and Rateless Coding}
\author{Subhankar Banerjee \qquad Sennur Ulukus\\
\normalsize Department of Electrical and Computer Engineering\\
\normalsize University of Maryland, College Park, MD 20742\\
\normalsize \emph{sbanerje@umd.edu} \qquad \emph{ulukus@umd.edu} }

\maketitle
\begin{abstract}
We consider a status update system consisting of a source, a sampler, a monitor, and an energy harvesting battery at the sampler. The capacity of the battery is $1$ unit of energy and the energy arrivals follow an independent and identically distributed (i.i.d.) Bernoulli process with parameter $p$. The sampler aims to sample fresh update packets from the source and transmit them to the monitor. The communication channel between the sampler and the monitor is error-prone, with the probability of successful transmission being $q$. Each update packet consists of $\ell$ sub-packets, where $\ell\geq2$. At time slot $t$, the sampler can transmit only one sub-packet. The transmitter employs a rateless coding scheme, under which the monitor successfully decodes an update packet after receiving $\ell$ coded sub-packets of that packet. Transmission of a sub-packet requires $1$ unit of energy. When there is no update packet available to transmit, the sampler has to decide whether to sample a fresh update packet or stay idle. When there is an update packet available for transmission and the battery has energy, the sampler has to decide whether to stay idle, transmit another sub-packet of the available packet, or drop that packet, sample a fresh packet and transmit its first sub-packet. We formulate this problem as a Markov decision process (MDP), and identify several structural properties of an optimal policy. We establish the existence of an optimal stationary policy and derive a lower bound of $\frac{\ell+0.11}{pq}$ on the optimal average age of the monitor. We propose a low-complexity policy with a threshold on the age of the monitor and a threshold on the age of the packet, and characterize its average age. With an appropriate choice of thresholds, the policy achieves an approximation factor of at most $\frac{3\ell-1}{2(\ell+0.11)}$. Finally, we compare its performance with that of an optimal policy for the MDP with a bounded state space.
\end{abstract}

\section{Introduction}
We consider a communication system that consists of a source, a sampler, a monitor, and an energy-harvesting battery at the sampler. The source governs a stochastic process that the monitor aims to track. The monitor aims to receive fresh update packets from the source so that it can track the source efficiently. We quantify the freshness of the system with the well-known metric of age of information \cite{YatesSurvey}. We consider that the communication channel is error-prone. There are examples in the literature where the transmitter employs standard automatic repeat request (ARQ), hybrid ARQ (HARQ) protocols, or employs different kinds of coding schemes such as rateless codes, maximum distance separable (MDS) codes, to mitigate the effects of the erasure channel, see e.g., \cite{najm2017status, yates2017timely, arafa2019timely, ceran2021reinforcement, ceran2019average, feng2019age, farazi2020average, wang2020age, arafa2020timely, arafa2021sample, li2022age, baknina2018coded}. Also, in the age of information literature, there are several works that consider an energy harvesting transmitter; see e.g., \cite{baknina2018coded, arafa2018age, arafa2019timely2, arafa2017age, arafa2018age4, arafa2019age}. 

In this work, we consider an age minimization problem, where a sampler equipped with energy harvesting capability employs a rateless code mechanism to transmit update packets. We assume that the energy arrival to the battery follows an i.i.d.~Bernoulli process, where the size of the battery is one unit. We assume that each update packet consists of $\ell$ sub-packets, where $\ell\geq2$. To combat the channel errors, the transmitter employs a rateless code. The monitor can only decode a packet if it receives $\ell$ coded sub-packets. \cite{baknina2018coded} studies the average age performance of a rateless code for an energy harvesting transmitter under different transmission schemes. However, \cite{baknina2018coded} assumes that when the transmission of a packet starts, it cannot stop the transmission in between and has to finish the transmission of all $\ell$ sub-packets. However, that may not be the optimal thing to do. As we want to minimize the average age of the system, the transmitter may want to drop a packet if it takes a long amount of time to transmit all $\ell$ sub-packets successfully. In this paper,  we consider that the transmitter can discard a stale packet and sample a new packet for the transmission. \cite{feng2019age} also optimizes the age of information for rateless codes and it considers a similar transmitter. However, \cite{feng2019age} does not consider an energy-harvesting battery in its model. With the introduction of an energy-harvesting battery, the problem becomes more challenging, as it imposes a constraint on how often we can discard a packet for which the receiver has already received one or more sub-packets.  

First, we derive a lower bound on the optimal average age of the monitor. Then, we formulate this problem with an MDP formulation. We show that there exists a stationary policy that is optimal for the considered problem. We identify several structural properties of an optimal policy. We show that an optimal policy has a threshold structure on the age of the packet for a fixed age of the monitor and a fixed number of successfully received sub-packets. When one more successful transmission is required to decode a packet, we show that if continuing transmission is as good as or better than sampling a new packet for a given age of the monitor, then the same holds for a larger age of the monitor with the same age of the packet. When there is no packet available for transmission, we show that sampling is optimal if the age of the monitor is large enough and provide sufficient conditions under which an optimal policy has a threshold structure on the age of the monitor. By employing some of the structures of an optimal policy, we propose a low-complexity policy with thresholds on the age of the monitor and the age of the packet. We characterize its average age and show that, with an appropriate choice of thresholds, the policy achieves an approximation factor of at most $\frac{3\ell-1}{2(\ell+0.11)}$, which is strictly less than $\frac{3}{2}$ for every $\ell\geq2$.

\section{System Model and Problem Formulation}
We consider a slotted time communication system that comprises a source, an energy harvesting sampler/scheduler, and a monitor. In each slot, the sampler can transmit at most one coded sub-packet. We denote the probability of successful transmission of a sub-packet by $q>0$. The monitor decodes an update packet after receiving $\ell$ coded sub-packets of that packet, where $\ell\geq2$. The sampler is equipped with an energy-harvesting battery. At the end of every slot, a unit of energy arrives at the battery with probability $p>0$. The energy arrivals and the channel outcomes are independent over time and independent of each other. 

We assume that the capacity of the battery is one unit of energy. At a given time slot $t$, if the battery has one unit of energy, then the sampler can either transmit a sub-packet of a previously sampled packet, or can drop the available packet, if any, sample a new packet and transmit its first coded sub-packet, or can stay idle.

For every transmission of a sub-packet, the sampler takes one unit of energy from the battery. Staying idle does not cost any energy for the sampler. We assume that sampling occurs at the beginning of a slot. Similarly, the transmission of a sub-packet also begins at the beginning of a slot and takes one time slot, and if the transmission is successful, the sub-packet reaches the monitor at the end of the slot. The energy arrivals and the channel realizations are independent of each other and over time as well. We denote a valid policy of the sampler with $\pi$. We denote the set of all valid causal policies with $\Pi$. After a successful reception of an update packet, the age of the monitor drops to the packet's generation time. We denote the instantaneous age of the monitor at time $t$, corresponding to a policy $\pi$, with $v^{\pi}(t)$. The average age of the system corresponding to a policy $\pi$ with an initial age $v_{0}$, is 
\begin{align}\label{chn11eq:1}
    \Delta^{\pi}(v_{0}) = \limsup_{T\rightarrow\infty} \frac{1}{T}\sum_{t=1}^{T} \mathbb{E}[v^{\pi}(t)|v^{\pi}(1)=v_{0}].
\end{align}
Thus, we are interested in the following optimization problem,
\begin{align}\label{ch11eq:2}
    \inf_{\pi\in{\Pi}} \Delta^{\pi}(v_{0}).
\end{align}
The feedback channel is instantaneous and error-free.

\begin{figure}[t]
	\centerline{\includegraphics[width = 0.7\columnwidth]{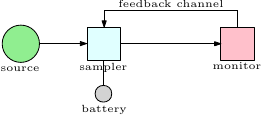}}
	\caption{The sampler can sample an update packet from the source any time it wants, i.e., the generate at-will model. The sampler is equipped with an energy-harvesting battery. The sampler can spend a unit of stored energy in the battery for transmission of a fresh update sub-packet to the monitor.}
	\label{chn11fig1}
\end{figure}

\section{Lower Bound and Structural Results}
\begin{theorem}\label{ch11th:7}
For a policy $\pi\in\Pi$, the average age of the monitor satisfies
\begin{align}\label{ch11eq:204}
    \Delta^\pi(v_0)\geq&\frac{\ell+0.11}{pq}.
\end{align}
\end{theorem}
The proof of this theorem is provided in Appendix~\ref{appen:ch11th:7}.

Now, we reformulate the problem in (\ref{chn11eq:1}) as a Markov decision process (MDP), and then we optimally solve that MDP. Next, we state important components of this MDP.

\textit{State:} A state of this system is defined with a vector of size four, $s=(v_{1},v_{2},c,d)$. We denote the state of the system at time $t$ with $s(t)$. The variable $v_{1}$ corresponds to the age of the monitor, and $v_{2}$ corresponds to the age of the recently sampled packet in the system. If there is a successful transmission of an update packet, i.e., if the monitor receives all the $\ell$ sub-packets of a packet, then we assume that the sampler has no available packet and we denote this state with $v_2$ taking the value $\infty$. The variable $c$ indicates the number of sub-packets of the available packet successfully received by the monitor. Thus, $c$ takes values from the set $\{0,1,\cdots,\ell-1\}$. The variable $d$ indicates whether the battery has energy or not, with $d=1$ or $d=0$, respectively. We denote the collection of all valid states with state space $\mathcal{S}$. For all states $s\in{\mathcal{S}}$, the age of a packet at the sampler is less than or equal to the age of the monitor, i.e., $v_{2}\leq v_{1}$. Thus,
\begin{align}
    \mathcal{S} \!=\! & \big\{(v_{1},v_{2},c,d) \;|\; (v_{1},v_{2})\!\in{\mathbb{N}^{2}}, v_{2}\leq v_{1}, c\in\{0,\!1,\!\cdots\!,\ell\!-\!1\}, \nonumber\\ \  & \ \ d\in{\{1\}}\big\} \cup \big\{(v_{1},\infty,0,d) \;|\; v_{1}\in{\mathbb{N}}, d\in{\{0,1\}}\big\}.
\end{align}
For simplicity of presentation, we denote a state $s=(v_{1},\infty,0,d)$ by $s_{d}^{v_1}$. Similarly, we denote a state $s=(v_1,v_2,c,d)$ with $v_2\neq\infty$ by $s_{v_2,d}^{v_1,c}$.

\textit{Action space:} We denote action of the sampler at time $t$ with $a(t)$, which can take values from set $\mathcal{A}=\{0,1,2\}$.  Action $a(t)=0$ implies that the sampler stays idle at time $t$. Similarly, action $a(t)=1$ implies that at time $t$, the sampler drops the packet in the service, samples a new packet, and transmits a corresponding sub-packet. Finally, action $a(t)=2$ implies that at time $t$, the sampler keeps transmitting sub-packets of the currently available packet at the sampler. Note that action $a=0$ is feasible in every state, action $a=1$ is feasible when $d=1$, and action $a=2$ is feasible when $d=1$ and $v_2\neq\infty$.

\textit{Cost:} We define cost corresponding to a state-action pair $(s,a)$, $s\in{\mathcal{S}}$, $a\in{\mathcal{A}}$, with $C(s,a)=v_{1}$. 

\textit{Transition probability:} The probability with which the system evolves from a state $s$ to a state $s'$, under an action $a$, with $P_{a}(s,s')$. If the sampler stays idle, i.e., $a=0$, the age of the monitor and the age of any available packet increase by one, and $c$ remains the same. Thus,
\begin{align}
    &P_0(s_{1}^{v_1},s_{1}^{v_1+1})=1, \ P_0(s_{v_2,0}^{v_1,c},s_{v_2+1,1}^{v_1+1,c})=p,\nonumber\\ 
    &P_0(s_{0}^{v_1},s_{0}^{v_1+1})=1-p,\ P_0(s_{v_2,1}^{v_1,c},s_{v_2+1,1}^{v_1+1,c})=1,\nonumber\\
    &P_0(s_{0}^{v_1},s_{1}^{v_1+1})\!=\!p, \ 
    P_0(s_{v_2,0}^{v_1,c},s_{v_2+1,0}^{v_1+1,c})\!=\!1\!-\!p.
\end{align}
If the sampler takes action $a=1$, the new packet has age $1$ in the next slot, and the number of its successfully received sub-packets is $1$ or $0$ according to the channel outcome. For any state $s=(v_{1},v_2,c,d)$ with age of the monitor $v_1$ and $d=1$, we have
\begin{align}
    &P_1(s,s_{1,1}^{v_1+1,1})=pq, \ P_1(s,s_{1,0}^{v_1+1,1})=(1-p)q,\nonumber\\
    &P_1(s,s_{1,1}^{v_1\!+\!1,0})\!=\!p(1\!-\!q),\ P_1(s,s_{1,0}^{v_1\!+\!1,0})\!=\!(1\!-\!p)(1\!-\!q).
\end{align}
For action $a=2$, if the transmission fails, both ages increase by one and $c$ remains the same. Thus,
\begin{align}
    &P_2(s_{v_2,1}^{v_1,c},s_{v_2+1,1}^{v_1+1,c})= p(1-q),\nonumber\\ &P_2(s_{v_2,1}^{v_1,c},s_{v_2+1,0}^{v_1+1,c})= (1-p)(1-q).
\end{align}
If $0\leq c\leq\ell-2$, a successful transmission increases $c$ by one, giving
\begin{align}
    &P_2(s_{v_2,1}^{v_1,c},s_{v_2+1,1}^{v_1+1,c+1})=pq,\nonumber\\ &P_2(s_{v_2,1}^{v_1,c},s_{v_2+1,0}^{v_1+1,c+1})=(1-p)q.
\end{align}
If $c=\ell-1$, a successful transmission leads to a packet decoding. Thus,
\begin{align}
    &P_2(s_{v_2,1}^{v_1,\ell-1},s_{1}^{v_2+1}) = pq,\nonumber\\ &P_2(s_{v_2,1}^{v_1,\ell-1},s_{0}^{v_2+1})=(1-p)q.
\end{align}
We denote the MDP with the above mentioned state space, action space, transition probability, and cost, with $\Delta$.

Now, we reformulate the average age of the system, under a policy $\pi$ and an initial state $s_{0}\in\mathcal{S}$ as
\begin{align}
    \Delta^{\pi}(s_{0}) \!=\! \limsup_{T\rightarrow\infty} \frac{1}{T} \sum_{t=1}^{T} \mathbb{E}_{\pi}\big[C(s(t),a(t))\!\;|\;\!s(1)\!=\!s_{0}\big].
\end{align}
For a given initial state $s_{0}$, we study in the following problem,
\begin{align}\label{ch11eq:4}
    \inf_{\pi\in{\Pi}} \Delta^{\pi}(s_{0}).
\end{align}

Note that, there exist some states for which if we do not choose those states as the initial state, then under any policy we would never visit those states. For example, consider state $(1,\infty,0,1)$, this particular state can never be visited by any policy, unless we choose this state to be the initial state for the system. We include such states in the state space $\mathcal S$, even though they may not be reachable from a given initial state.

Now, for the completeness of this work, we state some well-known results from the MDP literature \cite{bertsekas2012dynamic, puterman2014markov}. Let us assume that $0<\alpha<1$ and $s\in{\mathcal{S}}$, we denote the discounted cost corresponding to a policy $\pi$ with $V_{\alpha}^{\pi}(s)$, where
\begin{align}
    V_{\alpha}^{\pi}(s)=\mathbb{E}_{\pi}\left[\sum_{t=1}^{\infty}\alpha^{t-1}C(s(t),a(t))\mid s(1)=s\right].
\end{align}
We denote the optimal value function with $V_{\alpha}(s)$, where $V_{\alpha}(s)=\inf_{\pi}V_{\alpha}^{\pi}(s)$. We define $V_{\alpha}(s;a)$, $a\in{\{0,1,2\}}$ as
\begin{align}\label{ch11eq:j75}
    V_{\alpha}(s;a) = C(s,a) +\alpha \sum_{s'\in{\mathcal{S}}} P_{a}(s,s') V_{\alpha}(s').
\end{align}
From \cite{sennott1989average}, we know that, if for all $s\in{\mathcal{S}}$, $V_{\alpha}(s)$ is finite then, $V_{\alpha}(s)=\min_{a\in{\{0,1,2\}}}V_{\alpha}(s;a)$. Now, let us consider the following iteration with $V_{\alpha,0}(s)=0$, $s\in{\mathcal{S}}$ and $n\geq 1$,
\begin{align}
    V_{\alpha,n}(s) =& \min_{a\in{\{0,1,2\}}} \left\{ V_{\alpha,n}(s;a)\right\},\label{ch11eq:new9}\\
     V_{\alpha,n}(s;a)=&C(s,a) + \alpha \sum_{s'\in{\mathcal{S}}} P_{a}(s,s') V_{\alpha,n-1}(s').\label{ch11eq:newnew9}
\end{align}
From \cite{sennott1989average}, we say that,
\begin{align}\label{ch11eq:limit}
    \lim_{n\rightarrow\infty} V_{\alpha,n}(s) = V_{\alpha}(s).
\end{align}

We call a policy $\pi$ stationary, if action taken by the sampler at time $t$ depends only on state $s$ and is independent of the time index $t$. Under a policy $\pi$, we denote the action taken in state $s$ by $\pi(s)$. In the next theorem, we study the existence of a stationary policy that is optimal for the problem in (\ref{ch11eq:4}). 
\begin{theorem}\label{chn11th:1}
    There exists a stationary policy $\pi$ which is an optimal policy for the optimization problem,
    \begin{align}
        \inf_{\pi\in{\Pi}} \limsup_{T\rightarrow\infty} \frac{1}{T}\sum_{t=1}^{T} \mathbb{E}_{\pi}\big[C(s(t),a(t))\;|\;s(1)=s_{0}\big].
    \end{align}
\end{theorem}

The proof of this theorem is provided in Appendix~\ref{appen:ch11th:1}.

From Theorem~\ref{chn11th:1} and \cite{sennott1989average}, we know that for any arbitrary initial state $s_{0}$, the optimization problem in (\ref{ch11eq:4}) provides the same average age. Thus, without loss of generality, we assume that the initial state of the system is $s_{1}^\ell$. For the simplicity of presentation, in the rest of this paper, we omit the initial state notation from all expressions.

In the next lemma, we show two important properties of the discounted cost value function, leading us to a result about two properties of an optimal policy. First, we show that if action $a=0$ ($a=1$) is optimal for $V_{\alpha,n}(s_{v_2,1}^{v_1,c})$, then the same action is optimal for $V_{\alpha,n}(s_{v_2',1}^{v_1,c})$ for every $v_2'$ with $v_2\leq v_2'\leq v_1$. Moreover, $V_{\alpha,n}(s_{v_2,1}^{v_1,c}) = V_{\alpha,n}(s_{v_2',1}^{v_1,c})$.  
\begin{lemma}\label{ch11lemma:6}
   Let $v_2\leq v_2'\leq v_1$ and $a\in\{0,1\}$. For any $n\in\mathbb{N}$, if 
    \begin{align}\label{ch11eq:89}
        V_{\alpha,n}(s_{v_2,1}^{v_1,c};a) \leq V_{\alpha,n}(s_{v_2,1}^{v_1,c};2),
    \end{align}
    then
    \begin{align}\label{ch11eq:90}
        V_{\alpha,n}(s_{v_2',1}^{v_1,c};a) \leq V_{\alpha,n}(s_{v_2',1}^{v_1,c};2).
    \end{align}
  Moreover, under (\ref{ch11eq:89}), we have
  \begin{align}\label{ch11eq:91}
      V_{\alpha,n}(s_{v_2,1}^{v_1,c}) = V_{\alpha,n}(s_{v_2',1}^{v_1,c}).
  \end{align}
    Furthermore, if $a$ is optimal for $V_{\alpha,n}(s_{v_2,1}^{v_1,c})$, then $a$ is also optimal for $V_{\alpha,n}(s_{v_2',1}^{v_1,c})$ and
    \begin{align}\label{ch11eq:92}
        a\in\argmin_{b\in\{0,1\}}V_{\alpha,n}(s_1^{v_1};b).
    \end{align}
\end{lemma}

The proof of this lemma is provided in Appendix~\ref{appen:ch11:discounted}.

The next theorem follows directly from this lemma.
\begin{theorem}\label{ch11th:packet-age-threshold}
    There exists an optimal stationary policy $\pi^*$ such that, for $v_2\leq v_2'\leq v_1$, if $\pi^*(s_{v_2,1}^{v_1,c})\in\{0,1\}$, then $\pi^*(s_{v_2',1}^{v_1,c})\in\{0,1\}$.
\end{theorem}

In the next theorem, we show that there exists an optimal stationary policy such that after the first successful sub-packet transmission of a newly sampled packet, the sampler either stays idle or continues transmitting that packet in the next slot if the battery has energy.
\begin{theorem}\label{chn11nlemma:7}
    There exists an optimal stationary policy $\pi$ such that if $\pi(s)=1$ for a state $s$ with the age of the monitor $v_1$, then $\pi(s_{1,1}^{v_1+1,1})\in\{0,2\}$.
\end{theorem}

The proof of this theorem is provided in Appendix~\ref{appen:chn11nlemma:7}.

To prove the future results of this paper, we extend the countable state space $\mathcal{S}$ to an uncountable state space. Specifically, we assume that the age of the monitor $v_{1}$ and the age of the update packet $v_{2}$ can take values from the set of real numbers. We denote this new state space with $\bar{\mathcal{S}}$. Thus,
\begin{align}
    \bar{\mathcal S}=&\big\{s_{v_2,d}^{v_1,c}\mid (v_1,v_2)\in\mathbb R^2,\ c\in\{0,\ldots,\ell-1\},\ d\in\{0,1\}\big\}\nonumber\\
    &\cup\big\{s_d^{v_1}\mid v_1\in\mathbb R,\ d\in\{0,1\}\big\}.
\end{align}
We denote a new MDP $\bar{\Delta}$, with the state space $\bar{\mathcal{S}}$, the same action space, cost, and transition probability of the MDP $\Delta$. We denote the discounted cost value function on $\bar{\mathcal{S}}$ with $\bar{V}_{\alpha}(s)$, $s\in{\bar{\mathcal{S}}}$. Similar to (\ref{ch11eq:j75}), we also define $\bar{V}_{\alpha}(s;a)$, for $s\in\bar{\mathcal{S}}$ and $a\in\{0,1,2\}$. We also define $\bar{V}_{\alpha,n}(s)$ and $\bar{V}_{\alpha,n}(s;a)$ similar to (\ref{ch11eq:new9}) and (\ref{ch11eq:newnew9}). Note that, because of the structure of the transition probability of $\bar{\Delta}$, if $\bar{\Delta}$ starts with any arbitrary state $s\in\bar{\mathcal{S}}$, the evolution of states belongs to a countable subset of $\bar{\mathcal{S}}$. Depending on the initial state, this subset changes accordingly. For example, consider a state $s=(4.5, 3.5, 1,1)\in{\bar{\mathcal{S}}}$. Now, consider the following sets of states:
\begin{align}
    \mathcal{S}_{1} &= \big\{(4.5+x,3.5+x,c,d)\mid x\in\mathbb{N},\nonumber\\
    &\qquad c\in\{1,\ldots,\ell-1\},\ d\in\{0,1\}\big\},\\
    \mathcal{S}_{2} &= \big\{(3.5+x,\infty,0,d)\mid x\in\mathbb{N},\ d\in\{0,1\}\big\},\\
    \mathcal{S}_{3} &= \big\{(4.5+x,y,c,d)\mid (x,y)\in\mathbb{N}^{2},\nonumber\\
    &\qquad c\in\{0,\ldots,\ell-1\},\ d\in\{0,1\}\big\}.
\end{align}
Note that under any policy the evolution of state $s$ belongs to the set $\mathcal{S}\cup\mathcal{S}_{1}\cup\mathcal{S}_{2}\cup\mathcal{S}_{3}$, which is a countable subset of $\bar{\mathcal{S}}$. Thus, for any $s\in{\bar{\mathcal{S}}}$, and $0<\alpha<1$, the following holds,
\begin{align}
    \lim_{n\rightarrow\infty} \bar{V}_{\alpha,n}(s) &= \bar{V}_{\alpha}(s),\label{ch11eq:new134}\\
    \lim_{n\rightarrow\infty} \bar{V}_{\alpha,n}(s;a) &= \bar{V}_{\alpha}(s;a)
\end{align}
Also note that for any $s\in{\mathcal{S}}$, the following relation holds,
\begin{align}
    \bar{V}_{\alpha}(s) &= {V}_{\alpha}(s),\label{ch11eq:new135}\\
    \bar{V}_{\alpha}(s;a)&=V_{\alpha}(s;a).
\end{align}
The finite-horizon results in Observation~\ref{obs:1}, Lemma~\ref{ch11lemma:2}, Lemma~\ref{ch11lemma:ult}, Lemma~\ref{ch11lemma:4}, and Lemma~\ref{ch11lemma:6}, and Corollary~\ref{ch11corr:1} also hold for $\bar{V}_{\alpha,n}(s)$ and $\bar{V}_{\alpha,n}(s;a)$, for $s=s_{v_2,d}^{v_{1},c}\in\bar{\mathcal{S}}$, with $1\leq v_{2}\leq v_1$, and $s=s_{d}^{v_{1}}\in\bar{\mathcal{S}}$, with $v_{1}\geq 1$.

\begin{lemma}\label{ch11lemma:7}
    For $0<\alpha<1$, the function $\bar{V}_{\alpha}(s)$, $s=(v_{1},v_{2},c,d)\in{\bar{\mathcal{S}}}$, is a concave function of $v_{1}$. 
\end{lemma}

The proof of this lemma is provided in Appendix~\ref{appen:ch11lemma:7}.

Since $\bar{V}_{\alpha,n}(s)$ is a concave function of $v_{1}$, the left-sided derivative of $\bar{V}_{\alpha,n}(s)$ with respect to $v_{1}$ exists, which is
\begin{align}\label{ch11eq:leftsided}
     &\!\!\pdv{\bar{V}_{\alpha,n}(s)^{-}} {v_{1}}\!\!\nonumber\\& =\!\! \lim_{h\rightarrow 0+} \frac{\bar{V}_{\alpha,n}((v_{1},v_{2},c,d)) \!-\! \bar{V}_{\alpha,n}((v_{1}\!-\!h,v_{2},c,d))}{h}.
\end{align}

The following remark will be useful to prove future results.

\begin{remark} \label{ch11rem}
If $F(x)$ is an increasing concave function of $x$, then the following relation holds true,
\begin{align}
    \int_{x_{1}}^{x_{2}} \pdv{F(x)^{-}} {x} dx = F(x_{2}) - F(x_{1}).
\end{align}
\end{remark}

\begin{proposition}\label{ch11prop:left-optimal-action}
For $0<\alpha<1$, $n\geq1$, and $s=(v_1,v_2,c,d)\in\bar{\mathcal S}$, there exist $h>0$ and a feasible action $a$ such that for every $v_1'\in(v_1-h,v_1]$,
\begin{align}
    \bar{V}_{\alpha,n}((v_1',v_2,c,d);a)=&\bar{V}_{\alpha,n}((v_1',v_2,c,d)).
\end{align}
Moreover, for the same action $a$,
\begin{align}\label{ch11eq:j245}
    \pdv{\bar{V}_{\alpha,n}(s)^{-}}{v_1}=&\pdv{\bar{V}_{\alpha,n}(s;a)^{-}}{v_1}.
\end{align}
\end{proposition}

The proof of this proposition is provided in Appendix~\ref{appen:ch11lemma:7}.

\begin{theorem}\label{chn11th:4}
    For $0<\alpha<1$, $n\geq1$, and $1\leq v_2<v_1$, we have
    \begin{align}
        \pdv{\bar{V}_{\alpha,n}(s_1^{v_1})^{-}}{v_1}\geq&\pdv{\bar{V}_{\alpha,n}(s_{v_2,1}^{v_1,\ell-1})^{-}}{v_1},\label{ch11eq:169}\\
        \pdv{\bar{V}_{\alpha,n}(s_0^{v_1})^{-}}{v_1}\geq&\pdv{\bar{V}_{\alpha,n}(s_{v_2,0}^{v_1,\ell-1})^{-}}{v_1},\label{ch11eq:170}\\
        \pdv{\bar{V}_{\alpha,n}(s_1^{v_1})^{-}}{v_1}\geq&(1-q)\pdv{\bar{V}_{\alpha,n}(s_{v_2,0}^{v_1,\ell-1})^{-}}{v_1}.\label{ch11eq:171}
    \end{align}
\end{theorem}

The proof of this theorem is provided in Appendix~\ref{appen:chn11th:4}. 

In the next theorem, we show a threshold structure of an optimal policy.

\begin{theorem}\label{ch11th:5}
    Under an optimal policy $\pi^{*}$, if action $a=2$ is as good or better  than action $a=1$ for a state $s_{v_2,1}^{v_1,\ell-1}$, then for any state $s_{v_2,1}^{v_1+x,\ell-1}$, action $a=2$ would be as good as or better than action $a=1$, where $x\geq 0$.
\end{theorem}

\begin{Proof}
First, we show that the statement of this theorem holds for the discounted cost value function. To this end, for any $s_{v_2,1}^{v_1,\ell-1}\in{\mathcal{S}}$, we show the following
\begin{align}\label{ch11eq:187}
    &V_{\alpha}(s_{v_2,1}^{v_1,\ell-1};2) - V_{\alpha}(s_{v_2,1}^{v_1,\ell-1};1) \geq \nonumber\\& V_{\alpha}(s_{v_2,1}^{v_1+x,\ell-1};2) - V_{\alpha}(s_{v_2,1}^{v_1+x,\ell-1};1). 
\end{align}
Using a vanishing-discount argument similar to that in Theorem~\ref{chn11nlemma:7}, we obtain the statement of this theorem. Expanding $\bar{V}_{\alpha,n}(\cdot;1)$ and $\bar{V}_{\alpha,n}(\cdot;2)$ and applying Theorem~\ref{chn11th:4} and Remark~\ref{ch11rem}, we have
\begin{align}
    &\bar{V}_{\alpha,n}(s_{v_2,1}^{v_1,\ell-1};2) - \bar{V}_{\alpha,n}(s_{v_2,1}^{v_1,\ell-1};1) \geq \nonumber\\& \bar{V}_{\alpha,n}(s_{v_2,1}^{v_1+x,\ell-1};2) - \bar V_{\alpha,n}(s_{v_2,1}^{v_1+x,\ell-1};1).
\end{align}
Now, from (\ref{ch11eq:new134}) and (\ref{ch11eq:new135}), we have (\ref{ch11eq:187}). 
\end{Proof}

For a function $h^*$ on $\mathcal S$, we define $h^*(s;a)$ for $s\in\mathcal S$ and each feasible action $a$ at $s$ as
\begin{align}\label{ch11eq:j267}
    h^*(s;a)=&C(s,a)+\sum_{s'\in\mathcal S}P_a(s,s')h^*(s').
\end{align}
Let $\lambda$ be the optimal average age for $\Delta$. By the conditions verified in the proof of Theorem~\ref{chn11th:1}, \cite{sennott1989average} gives a sequence $\alpha_k\rightarrow 1$ along which we define
\begin{align}
    h^*(s)=&\lim_{k\rightarrow\infty}\big[V_{\alpha_k}(s)-V_{\alpha_k}(s_1^\ell)\big],\quad s\in\mathcal S.\label{ch11eq:j267a}
\end{align}
From \cite{sennott1989average}, we have: 
\begin{align}\label{ch11eq:j268}
    h^*(s)+\lambda=\min_a h^*(s;a).
\end{align}
From \cite{sennott1989average}, we know that an action that minimizes the right hand side of (\ref{ch11eq:j268}) is optimal for state $s$ corresponding to the average cost problem in (\ref{ch11eq:4}).
\begin{remark}\label{ch11rem:2}
    Similar to Lemma~\ref{ch11lemma:2}, we can show that $h^{*}(s)$ is an increasing function of $v_{1}$. 
\end{remark}
\begin{theorem}\label{ch11th:6}
    For any state $s_1^{v_1}\in\mathcal S$ with $v_1>\lambda-\ell$, we have $h^*(s_1^{v_1};1)<h^*(s_1^{v_1};0)$. Thus, action $a=1$ is optimal for $s_1^{v_1}$.
\end{theorem}

\begin{Proof}
First, suppose that action $a=0$ is optimal for $s_1^{v_1}$ with $v_1>\lambda$. From (\ref{ch11eq:j268}) and the monotonicity of $h^*$, we have
\begin{align}
    h^*(s_1^{v_1})+\lambda=&v_1+h^*(s_1^{v_1+1})\geq v_1+h^*(s_1^{v_1}),
\end{align}
which contradicts $v_1>\lambda$. Thus, action $a=1$ is optimal for every $v_1>\lambda$.

Now, consider two systems starting from $s_1^{v_1+1}$ and $s_1^{v_1}$, respectively. In the first system, we take action $a=1$ in slot $1$ and take an optimal action that minimizes (\ref{ch11eq:j268}) thereafter. In the second system, take the same actions using the same energy arrivals and channel outcomes. The first packet can be decoded at the earliest at the end of slot $\ell$. Thus, the age of the monitor in the first system is one unit larger in each of the first $\ell$ slots. At the beginning of slot $\ell+1$, $v_2$, $c$, and $d$ are the same in both systems, and the age of the monitor in the first system is at least as large as that in the second system. Thus, using the monotonicity of $h^*$ in slot $\ell+1$, we have
\begin{align}\label{ch11eq:j270}
    h^*(s_1^{v_1+1};1)-h^*(s_1^{v_1};1)\geq&\ell.
\end{align}
If action $a=1$ is optimal for $s_1^{v_1+1}$, then
\begin{align}
    h^*(s_1^{v_1};0)\!-\!h^*(s_1^{v_1};1)\!=\!&v_1\!-\!\lambda\!+\!h^*(s_1^{v_1+1};1)-h^*(s_1^{v_1};1),\\
        \geq&v_1-\lambda+\ell.
\end{align}
    Hence, action $a=1$ is optimal for $s_1^{v_1}$ whenever $v_1>\lambda-\ell$ and action $a=1$ is optimal for $s_1^{v_1+1}$. Starting from $v_1>\lambda$, backward induction proves the theorem.
\end{Proof}
Next we study structural properties of an optimal policy for state $s_{1}^{v_{1}}$.

\begin{theorem}\label{ch11th:no-packet-threshold}
    If
    \begin{align}
        (\ell+2)pq+\frac{p}{\ell}(pq)^{\ell+1}\geq&q+\frac{\ell-1}{2},
    \end{align}
    then there exists an optimal stationary policy for $\Delta$ that chooses $a=0$ at $s_1^{v_1}$ for $v_1<W$ and chooses $a=1$ at $s_1^{v_1}$ for $v_1\geq W$, where $W\in\{\ell,\ell+1\}$.
\end{theorem}

The proof of this theorem is provided in Appendix~\ref{appen:ch11th:no-packet-threshold}. 

Next, for $\ell=2$, we show that an optimal policy has a threshold structure for states $s_{1}^{v_{1}}$ under a different condition on $p$ and $q$.

\begin{theorem}\label{ch11th:no-packet-threshold-ell2}
    For $\ell=2$, if 
    \begin{align}
        pq(3p-1)\geq1-p,
    \end{align}
    then there exists an optimal stationary policy for $\Delta$ that chooses $a=0$ at $s_1^{v_1}$ for $v_1<W$ and chooses $a=1$ at $s_1^{v_1}$ for $v_1\geq W$, where $W\in\{2,3\}$.
\end{theorem}

The proof of this theorem is provided in Appendix~\ref{appen:ch11th:no-packet-threshold-ell2}. 

As in (\ref{ch11eq:j267a}), we define the relative value function for the states $s\in\bar{\mathcal{S}}$ as
\begin{align}
    \bar{h}^*(s)=&\lim_{k\rightarrow\infty}\big[\bar{V}_{\alpha_k}(s)-\bar{V}_{\alpha_k}(s_1^\ell)\big].
\end{align}
We can show that $\bar{h}^*(s)$ exists. By Lemma~\ref{ch11lemma:2} and Lemma~\ref{ch11lemma:7}, the monotonicity and concavity of $\bar{V}_{\alpha}$ in $v_1$ also hold for $\bar{h}^*$. We define $\bar{h}^*(s;a)$ as in (\ref{ch11eq:j267}) for $\bar{\Delta}$. On $\mathcal S$, we have $\bar{h}^*(s)=h^*(s)$ and $\bar{h}^*(s;a)=h^*(s;a)$.

\begin{theorem}
    Let
    \begin{align}\label{ch11eq:199}
        v_1'=\min\big\{v_1\mid s_1^{v_1}\in\mathcal S,\ \bar{h}^*(s_1^{v_1};1)\leq\bar{h}^*(s_1^{v_1};0)\big\}.
    \end{align}
    If
    \begin{align}\label{ch11eq:n199}
        1+\pdv{\bar{h}^*(s_1^{v_1+1})^{-}}{v_1}\geq\pdv{\bar{h}^*(s_1^{v_1};1)^{-}}{v_1}
    \end{align}
    holds for every real $v_1\geq v_1'$, then there exists an optimal stationary policy for $\Delta$ that chooses $a=0$ at $s_1^{v_1}$ for $v_1<v_1'$ and chooses $a=1$ at $s_1^{v_1}$ for $v_1\geq v_1'$.
\end{theorem}

\begin{Proof}
    The set in (\ref{ch11eq:199}) is nonempty by Theorem~\ref{ch11th:6}. We have
    \begin{align}\label{ch11eq:203}
        \bar{h}^*(s_1^{v_1};0)=v_1+\bar{h}^*(s_1^{v_1+1}).
    \end{align}
    From (\ref{ch11eq:n199}) and (\ref{ch11eq:203}), for every real $v_1\geq v_1'$, we have
    \begin{align}
        \pdv{\bar{h}^*(s_1^{v_1};0)^{-}}{v_1}\geq\pdv{\bar{h}^*(s_1^{v_1};1)^{-}}{v_1}.
    \end{align}
    Integrating this inequality from $v_1'$ to $v_1$ and using Remark~\ref{ch11rem} and (\ref{ch11eq:199}), we obtain
    \begin{align}
        \bar{h}^*(s_1^{v_1};0)-\bar{h}^*(s_1^{v_1};1)\geq\bar{h}^*(s_1^{v_1'};0)-\bar{h}^*(s_1^{v_1'};1)\geq 0.
    \end{align}
    Thus, for $s_1^{v_1}\in\mathcal S$ with $v_1\geq v_1'$, action $a=1$ minimizes the right-hand side of (\ref{ch11eq:j268}). For $v_1<v_1'$, action $a=0$ is optimal by the definition of $v_1'$ in (\ref{ch11eq:199}), which proves this theorem.
\end{Proof}

We consider a policy $\bar{\pi}$ with a threshold on the age of the monitor, $v_{th,1}\in\{1,2,\ldots\}$, and a threshold on the age of the packet, $v_{th,2}\in\{\ell,\ell+1,\ldots\}\cup\{\infty\}$. If the battery is empty ($d=0$), the sampler chooses action $a=0$. When $d=1$, the sampler proceeds as follows.
\begin{enumerate}
    \item\label{step:no-packet} If $c=0$ and $v_1<v_{th,1}$, the sampler chooses action $a=0$. Once $v_1\geq v_{th,1}$, the sampler keeps sampling a new packet and transmits its first sub-packet in each slot with $d=1$ until a first sub-packet is successfully transmitted.
    \item For a packet with $1\leq c<\ell$, the sampler transmits its $(c+1)$th sub-packet if $d=1$ and $v_2<v_{th,2}$.
    \item For a packet with $1\leq c<\ell$, if $d=1$ and $v_2\geq v_{th,2}$, the sampler drops the packet and applies the no-packet rule described in Step~\ref{step:no-packet} in the same slot.
    \item The sampler uses the same packet-age threshold $v_{th,2}$ for every packet and every $c\in\{1,\ldots,\ell-1\}$.
\end{enumerate}
We denote by $\bar{\Pi}$ the set of policies obtained by varying $v_{th,1}$ and $v_{th,2}$. We denote a policy that minimizes the average age of the monitor over $\bar{\Pi}$ by $\bar{\pi}^{*}$.

We now evaluate the average age under a policy $\bar{\pi}\in\bar{\Pi}$ with fixed thresholds $v_{th,1}$ and $v_{th,2}$. As in the proof of Theorem~\ref{ch11th:no-packet-threshold}, each interval begins in the slot after a decoding and ends in the slot of the next decoding. Let $Y_i$ be the monitor age at the beginning of interval $i$ and $X_i$ be its length. The accumulated age in interval $i$ is $Y_iX_i+\frac{X_i(X_i-1)}{2}$.

 Note that the pairs of accumulated age in an interval and interval length are i.i.d. across the even intervals and across the odd intervals. Applying the renewal-reward theorem separately to the even and odd intervals, we obtain
\begin{align}\label{ch11eq:n179}
    \Delta^{\bar{\pi}}(s_0)=&\frac{\mathbb E[Y_iX_i]+\frac{1}{2}\big(\mathbb E[X_i^2]-\mathbb E[X_i]\big)}{\mathbb E[X_i]}.
\end{align}

After a successful transmission of a first sub-packet, the sampler has $v_{th,2}-1$ slots to deliver the remaining $\ell-1$ sub-packets. In these slots, the sampler transmits whenever the battery has energy. For the packet to be decoded $y-1$ slots after its first successful transmission, there must be $\ell-2$ successes in the first $y-2$ slots and a success in the last slot. Thus, the probability $\rho$ of decoding before the cutoff and the distribution of $Y_i$ are
\begin{align}
    &\rho=\sum_{y=\ell}^{v_{th,2}}\binom{y-2}{\ell-2}(pq)^{\ell-1}(1-pq)^{y-\ell},\label{ch11eq:j319}\\
   &p_y\triangleq\mathbb P(Y_i\!=\!y)\!=\!\frac{1}{\rho}\binom{y\!-\!2}{\ell\!-\!2}(pq)^{\ell\!-\!1}(1\!-\!pq)^{y\!-\!\ell},\  \ell\leq y\leq v_{th,2}.\label{ch11eq:j320}
\end{align}

Let $T_i$ be the number of slots from the slot after the first successful transmission of a first sub-packet in interval $i$ through the decoding slot of that interval. For $v_{th,2}<\infty$, with probability $\rho$, the monitor decodes that packet. In this case, from (\ref{ch11eq:j320}), $T_i$ has the distribution of $Y_i'-1$, where $Y_i'$ has the same distribution as $Y_i$. With probability $1-\rho$, the sampler spends $v_{th,2}-1$ slots on that packet and then needs $\bar X$ additional slots to successfully transmit the first sub-packet of a new packet, where $\bar X$ is geometric with parameter $pq$. Let $T_i'$ be the number of slots from the slot after this success through the decoding slot. Then, $T_i'$ has the same distribution as $T_i$ and is independent of $\bar X$. Thus, for $t=1,2,\ldots$, we have
\begin{align}\label{ch11eq:j322a}
    \mathbb P(T_i=t)=&\rho\mathbb P(Y_i'-1=t)\nonumber\\
    &+(1-\rho)\mathbb P(v_{th,2}-1+\bar X+T_i'=t).
\end{align}
Thus,
\begin{align}
    \mathbb E[T_i]=&\rho\sum_{y=\ell}^{v_{th,2}}(y-1)p_y\nonumber\\
    &+(1-\rho)\left(v_{th,2}-1+\frac{1}{pq}+\mathbb E[T_i]\right).\label{ch11eq:j322c}
\end{align}
Solving (\ref{ch11eq:j322c}) for $\mathbb E[T_i]$, we obtain
\begin{align}\label{ch11eq:j322}
    \mathbb E[T_i]=&\sum_{y=\ell}^{v_{th,2}}(y-1)p_y+\frac{1-\rho}{\rho}\left(v_{th,2}-1+\frac{1}{pq}\right).
\end{align}
Similarly, we have
\begin{align}\label{ch11eq:nj330}
    \mathbb{E}[T_i^2]=& \sum_{y=\ell}^{v_{th,2}}(y-1)^2p_y\nonumber\\&\ \ +{(1-\rho)}\mathbb E[(v_{th,2}-1+\bar X+T_i')^2].
\end{align}
Now
\begin{align}\label{ch11eq:j323b}
    &\mathbb E[(v_{th,2}-1+\bar X+T_i')^2]=\left(v_{th,2}-1+\frac{1}{pq}\right)^2+\frac{1-pq}{(pq)^2}\nonumber\\
    &+2\left(v_{th,2}-1+\frac{1}{pq}\right)\mathbb E[T_i]+\mathbb E[T_i^2].
\end{align}
Substituting (\ref{ch11eq:j323b}) to (\ref{ch11eq:nj330}) and solving for $\mathbb E[T_i^2]$, we obtain
\begin{align}\label{ch11eq:j323}
    \mathbb E[T_i^2]=&\sum_{y=\ell}^{v_{th,2}}(y-1)^2p_y+\frac{1-\rho}{\rho}\Bigg[\left(v_{th,2}-1+\frac{1}{pq}\right)^2\nonumber\\
    &+\frac{1-pq}{(pq)^2}+2\left(v_{th,2}-1+\frac{1}{pq}\right)\mathbb E[T_i]\Bigg].
\end{align}

For $v_{th,2}=\infty$, we have $\rho=1$. In this case, $T_i$ is the sum of $\ell-1$ independent geometric random variables with parameter $pq$, one for each remaining sub-packet. Thus,
\begin{align}
    \mathbb E[T_i]=\frac{\ell-1}{pq},\ 
    \mathbb E[T_i^2]=\frac{(\ell-1)(\ell-pq)}{(pq)^2}.\label{ch11eq:j323c}
\end{align}

Given $Y_i=y$, let $w(y)=1+(v_{th,1}-y)^+$ denote the first slot of interval $i$ in which the age of the monitor is at least $v_{th,1}$. The battery has energy in that slot if energy arrives at the end of the preceding decoding slot or at the end of any of the $w(y)-1$ idle slots. Thus, given $Y_i=y$, the probability of no successful transmission in slot $w(y)$ is
\begin{align}\label{ch11eq:j324}
    f(y)=&1-q\left(1-(1-p)^{w(y)}\right).
\end{align}

If the first sub-packet is successfully transmitted in slot $w(y)$, then $X_i=w(y)+T_i$. Otherwise, the sampler needs an additional number of slots with the distribution of $\bar X$ to successfully transmit the first sub-packet. In either case, the number of slots after that success through the decoding on interval $i$ is independent of $Y_i$ and the time up to the success. Thus, using $\bar X$ and $T_i'$ for the two independent durations in the second case, for $t=1,2,\ldots$, we have
\begin{align}\label{ch11eq:j324a}
    \mathbb P(X_i=t\mid Y_i=y)=&(1-f(y))\mathbb P(w(y)+T_i=t)\nonumber\\
    &+f(y)\mathbb P(w(y)+\bar X+T_i'=t).
\end{align}
Thus, we obtain
\begin{align}
    \mathbb E[X_i\mid Y_i=y]=&(1-f(y))\mathbb E[w(y)+T_i]\nonumber\\
    &+f(y)\mathbb E[w(y)+\bar X+T_i'],\\
    =&w(y)+\mathbb E[T_i]+\frac{f(y)}{pq},\label{ch11eq:j325}\\
    \mathbb E[X_i^2\mid Y_i=y]=&(1-f(y))\mathbb E[(w(y)+T_i)^2]\nonumber\\
    &+f(y)\mathbb E[(w(y)+\bar X+T_i')^2]\nonumber\\
    =&w(y)^2+2w(y)\mathbb E[T_i]+\mathbb E[T_i^2]\nonumber\\
    &+f(y)\left(\frac{2(w(y)+\mathbb E[T_i])}{pq}+\frac{2-pq}{(pq)^2}\right).\label{ch11eq:j326}
\end{align}
The moments of $T_i$ in (\ref{ch11eq:j325}) and (\ref{ch11eq:j326}) are given by (\ref{ch11eq:j322}) and (\ref{ch11eq:j323}) for finite $v_{th,2}$ and by (\ref{ch11eq:j323c}) for $v_{th,2}=\infty$. From (\ref{ch11eq:j320}), (\ref{ch11eq:j325}), and (\ref{ch11eq:j326}), we obtain
\begin{align}
    \mathbb E[X_i]=&\sum_{y=\ell}^{v_{th,2}}p_y\left(w(y)+\mathbb E[T_i]+\frac{f(y)}{pq}\right),\label{ch11eq:j327}\\
    \mathbb E[X_i^2]=&\sum_{y=\ell}^{v_{th,2}}p_y\mathbb E[X_i^2\mid Y_i=y],\label{ch11eq:j328}\\
    \mathbb E[Y_iX_i]=&\sum_{y=\ell}^{v_{th,2}}yp_y\left(w(y)+\mathbb E[T_i]+\frac{f(y)}{pq}\right).\label{ch11eq:j329}
\end{align}
If $v_{th,1}\leq\ell$, then $w(y)=1$ for all $y\geq\ell$. Thus, from (\ref{ch11eq:j324}) and (\ref{ch11eq:j325}), $\mathbb E[X_i\mid Y_i=y]$ is independent of $y$. Hence, we have $\mathbb E[Y_iX_i]=\mathbb E[Y_i]\mathbb E[X_i]$. In this case, (\ref{ch11eq:n179}) reduces to
\begin{align}\label{ch11eq:j330}
    \Delta^{\bar{\pi}}(s_0)=&\mathbb E[Y_i]+\frac{\mathbb E[X_i^2]-\mathbb E[X_i]}{2\mathbb E[X_i]}.
\end{align}

\begin{theorem}\label{ch11th:two-threshold-approximation}
    Let us denote the policy $\bar{\pi}$ with $v_{th,1}=\ell$ and $v_{th,2}=\infty$ as $\bar{\pi}_{(\ell,\infty)}$. Then, the following holds:
    \begin{align}
        \Delta^{\bar{\pi}_{(\ell,\infty)}}(s_1^\ell)\leq&\frac{3\ell-1}{2(\ell+0.11)}\Delta^{\pi^*}(s_1^\ell).
    \end{align}
\end{theorem}
\begin{Proof}
Note that $\bar{\pi}_{(\ell,\infty)}$ follows the policy $\pi$ in the proof of Theorem~\ref{ch11th:no-packet-threshold}. Thus, from (\ref{ch11eq:j278}) and (\ref{ch11eq:j330}), we have
\begin{align}\label{ch11eq:j331}
    \Delta^{\bar{\pi}_{(\ell,\infty)}}(s_1^\ell)=&\frac{3\ell-1}{2pq}.
\end{align}
Now, this theorem immediately follows from the lower bound on the minimum average age of the monitor in Theorem~\ref{ch11th:7}.
\end{Proof}
Since the policy with thresholds $(v_{th,1},v_{th,2})=(\ell,\infty)$ belongs to $\bar{\Pi}$, the same approximation guarantee holds for $\bar{\pi}^{*}$.

\begin{figure}[t]
	\centerline{\includegraphics[width = 0.75\columnwidth]{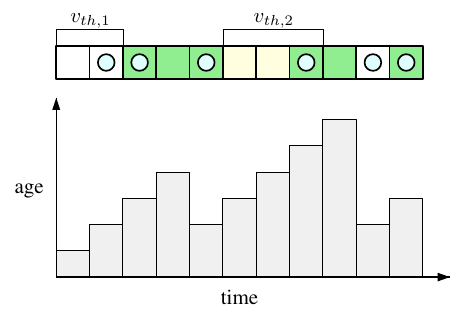}}
	\caption{Age evolution under policy $\bar{\pi}\in\bar{\Pi}$ for $\ell=2$, $p=1$, $v_{th,1}=2$, and $v_{th,2}=3$. Blue circles indicate sampling, green boxes indicate successful sub-packet transmissions, and yellow boxes indicate failed transmissions of second sub-packets.}
	\label{chn11fig2}
	\vspace*{-0.4cm}
\end{figure}

\section{Numerical Result}

For numerical evaluation, we consider $\ell=2$ and assume that the age of the monitor is bounded by an integer $K\geq2$. We denote this bounded state space with $\mathcal{S}_{K}$. Thus,
\begin{align}\label{ch11eq:190}
    &\mathcal{S}_{K} = \big\{(v_{1},v_{2},c,d)\;|\;(v_{1},v_{2})\in{N^{2}}, v_{1}\leq K, v_{2}\leq v_{1},  (c,d)\nonumber\\
    &\in{\{0,1\}^{2}}\big\} \cup \big\{(v_{1},\infty,0,d)\;|\;v_{1}\in{N}, v_{1}\leq K, d\in{\{0,1\}}\big\}.
\end{align}
We denote the transition probability from a state $s=(v_{1},v_{2},c,d)$ to $s'=(v_{1}',v_{2}',c',d)$, $(s,s')\in{\mathcal{S}_{K}^{2}}$, under an action $a$ with $P_{a}(s,s';K)$, which we define as follows,
\begin{align}\label{ch11eq:191}
    P_{a}(s,s';K)= \begin{cases}
        P_{a}(s,s''),  & v_{2}'=v_{2}''=\infty, \\ &v_{1}'=\min\{{K,v_{1}''}\}, \\  P_{a}(s,s''),  & v_{2}''\neq\infty, \\ &v_{1}'=\min\{{K,v_{1}''}\}, \\&v_{2}'=\min\{{K,v_{2}''}\},
    \end{cases}
\end{align}
where $s''=(v_{1}'',v_{2}'',c',d')\in\mathcal S$ is a state with $P_a(s,s'')>0$ satisfying the corresponding conditions in (\ref{ch11eq:191}). If no such state exists, we take $P_a(s,s';K)=0$. We denote the MDP with state space of (\ref{ch11eq:190}), transition probability of (\ref{ch11eq:191}), cost and  action space of $\Delta$, with $\Delta_{K}$. Now, we consider 
the following iteration on $n\in{\mathbb{N}}$, for $s\in{\mathcal{S}_K}$,
\begin{align}
    &h^{n+1}(s) \!=\! (1\!-\!\gamma) h^{n}(s) \!+\! \min_{a} \{C(s,a)\!+\! \tau\!\sum_{s'\in{\mathcal{S}}}\! P_{a}(s,s';K) \nonumber\\& h^{n}(s')\}  - \min_{a}\{C(t,a) + \gamma \sum_{s'\in{\mathcal{S}}} P_{a}(t,s';K) h^{n}(s')\},
\end{align}
where $t=(2,\infty,0,1)$, $0<\gamma<1$, and $h^{0}(s)=0$, for all $s\in{\mathcal{S}}$. From \cite{bertsekas2012dynamic}, we say that,
\begin{align}\label{ch11eq:n161}
    &\lim_{n\rightarrow\infty} h^{n}(s) =  \frac{h^{*}(s)}{\tau}, \\ &\lim_{n\rightarrow\infty} \min_{a}\{C(t,a) + \gamma \sum_{s'\in{\mathcal{S}}} P_{a}(t,s';K) h^{n}(s')\}=\lambda,
\end{align}
where $\lambda$ is the optimal average cost for $\Delta_{K}$, and $h^{*}(s)$ follows the following relation,
\begin{align}\label{ch11eq:195}
    h^{*}(s) +\lambda = \min_{a} \{C(s,a)+\sum_{s'\in{\mathcal{S}}} P_{a}(s,s';K) h^{*}(s')\}.
\end{align}
We define $h^{*}(s;a)$ as
\begin{align}
    h^{*}(s;a)=C(s,a)+\sum_{s'\in{\mathcal{S}}} P_{a}(s,s';K) h^{*}(s').
\end{align}
Also, note that a stationary policy that satisfies the right-hand side of (\ref{ch11eq:195}) is optimal for the MDP $\Delta_K$, and we denote it with $\pi_K^{*}$.

\begin{figure}[t]
    \centering
    \includegraphics[width=0.9\columnwidth]{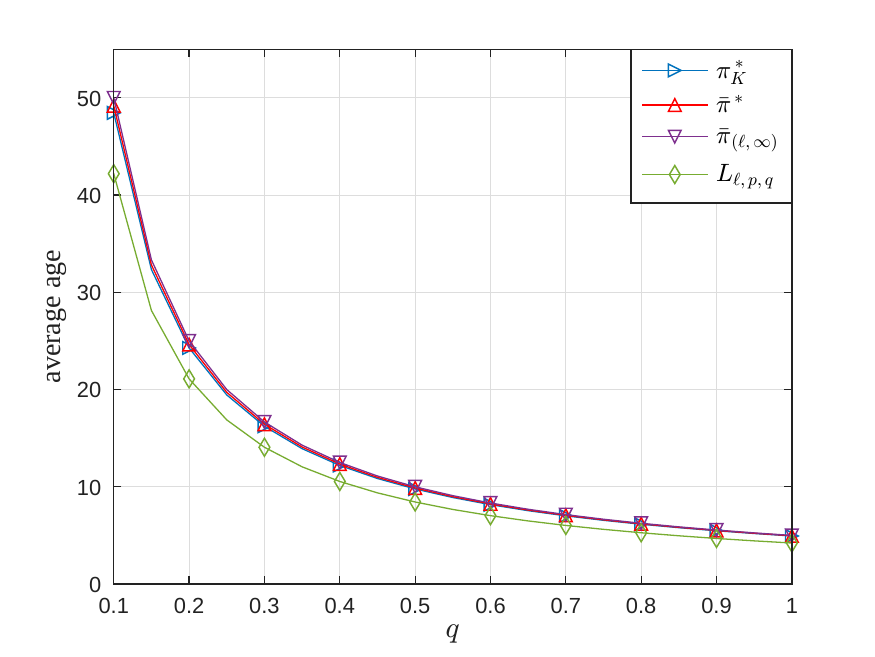}
    \caption{Average age as a function of $q$ for $p=0.5$ and $\ell=2$.}
    \label{chn11fig3}
\end{figure}

For Fig.~\ref{chn11fig3}, we set $p=0.5$ and $\ell=2$ and vary $q$ from $0.10$ to $1$. We also take $K=1000$. For each $q$, we consider the two-threshold policy $\bar{\pi}$ for all pairs $(v_{th,1},v_{th,2})\in\{1,\ldots,100\}^{2}$ and also include the  $\bar{\pi}_{(\ell,\infty)}$. We assign infinite average age to pairs with $v_{th,2}<\ell$, since the monitor cannot decode a packet under these policies. We denote the policy with the smallest average age by $\bar{\pi}^{*}$. We evaluate the rest of the policies by (\ref{ch11eq:n179}), (\ref{ch11eq:j327}), (\ref{ch11eq:j328}), and (\ref{ch11eq:j329}).

Fig.~\ref{chn11fig3} shows the average ages of $\pi_{K}^{*}$, $\bar{\pi}^{*}$, and $\bar{\pi}_{(\ell,\infty)}$, together with the lower bound in Theorem~\ref{ch11th:7}. At $q=0.10$, $\bar{\pi}^{*}$ uses $(v_{th,1},v_{th,2})=(9,54)$, reducing the average age from $50$ under $(\ell,\infty)$ to $49.19$.

\section{Conclusion}

We studied average age minimization in a status update system where a sampler is equipped with an energy-harvesting battery of capacity one unit. The sampler uses a rateless code, and the monitor decodes an update after receiving $\ell$ coded sub-packets. For arbitrary $\ell\geq2$, we formulated the problem as an MDP and established the existence of an optimal stationary policy. When the battery is full and there is no packet in progress, we showed that sampling is optimal at sufficiently large age of the monitor and derived sufficient conditions for a sampling threshold. For a packet in progress, we established a packet-age threshold above which an optimal policy can idle or sample a new packet. We also showed that, when one successful sub-packet remains and the packet age is fixed, continuing remains at least as good as restarting at all higher monitor ages once this comparison holds. We derived the lower bound $L_{\ell,p,q}=\frac{\ell+0.11}{pq}$ on the optimal average age and characterized the average age under a two-threshold policy. Using this lower bound, we showed that $\bar{\pi}_{(\ell,\infty)}$ achieves an approximation factor of at most $\frac{3\ell-1}{2(\ell+0.11)}$, which is strictly smaller than $\frac{3}{2}$ for every $\ell\geq2$. 
\appendices
\section{Proof of Theorem~\ref{ch11th:7}}\label{appen:ch11th:7}
\begin{Proof}
Let us consider a constant $\delta>0$. For simplicity of the presentation, we define
\begin{align}
    r=pq, \quad b=\frac{\ell-1+\delta}{r},\quad x^+=\max\{x,0\}.
\end{align}
To prove (\ref{ch11eq:204}), we show that $\mathbb E[\sum_{t=1}^{T}(v^\pi(t)-b)]$ is lower bounded by a finite constant independent of $T$.

\textit{Step 1: Lower bounding the age in an interval.}

We denote the slot of the $n$th successful sub-packet transmission under $\pi$ by $\tau_n$, where $\tau_n=\infty$ if the $n$th success never occurs and we assume that $\tau_0=0$. We denote the slots from $\tau_n+1$ through $\tau_{n+1}$ by interval $n$, for $n\geq0$ with $\tau_n<\infty$. For $n\geq1$, let $X_n=\tau_{n+1}-\tau_n$ if $\tau_{n+1}<\infty$, and $X_n=\infty$ otherwise. Let $\mathcal E_n$ be the event that $\tau_n<\infty$ and the $n$th successful sub-packet transmission does not lead to the decoding of the corresponding packet in slot $\tau_n$. Immediately after the successful transmission in slot $\tau_n$, the battery is empty before any possible energy arrival at the end of that slot. Let $G_n$ be the time to the next successful sub-packet transmission of a policy $\pi'$ that transmits whenever it has energy, starting from this instant. We couple $\pi'$ with $\pi$ using the same energy arrivals in each slot and the same channel outcomes on corresponding transmission attempts in interval $n$. If $\tau_n=\infty$, we define $G_n$ as a geometric random variable with parameter $r$, drawn independently of the system randomness and of $(G_i)_{i\neq n}$. Thus, $X_n\geq G_n$ almost surely, and $G_n$ is geometrically distributed with parameter $r$.

Let $\mathcal{F}_n$ be the $\sigma$-algebra generated by the system history through the successful transmission in slot $\tau_n$, before the energy arrival at the end of that slot. This history includes the energy arrivals, the channel outcomes, the actions selected by $\pi$, and, if $\pi$ is randomized, the auxiliary draws used to select those actions. Then, $\mathcal F_n$ determines $\tau_n$, $\mathcal E_n$, and $X_i$ for $1\leq i<n$. On $\{\tau_n<\infty\}$, it also determines $G_i$ for $1\leq i<n$ and the collection $(G_j)_{j\geq n}$ is jointly independent of $\mathcal F_n$.

Let $n\geq\ell+1$ and suppose that $\tau_n<\infty$. The generation time of the freshest decoded packet at the monitor at the beginning of slot $\tau_n+1$ is at most $\tau_{n-\ell+1}$. If a packet is not decoded in slot $\tau_n$, i.e., if the event $\mathcal{E}_n$ occurs, then any packet decoding up to that slot must have occurred by slot $\tau_{n-1}$. Thus, on the event $\mathcal{E}_n$, the generation time of the freshest decoded packet at the monitor at the beginning of slot $\tau_n+1$ is at most $\tau_{n-\ell}$. Since the generation time of the freshest decoded packet at the monitor remains the same at all the slots of interval $n$, for $1\leq j\leq X_n$, we have
\begin{align}
    v^\pi(\tau_n+j)\geq&\tau_n+j-\tau_{n-\ell+1}+\bm{1}_{\mathcal E_n}(\tau_{n-\ell+1}-\tau_{n-\ell})\nonumber\\
    =&\sum_{i=n-\ell+1}^{n-1}X_i+j+\bm{1}_{\mathcal E_n}X_{n-\ell}.\label{ch11eq:205}
\end{align}

\textit{Step 2: Lower bounding the sum of the age up to slot $T$.}

We fix an integer $M\geq b$. We define
\begin{align}
    \tilde X_n\!=\!\min\{X_n,M\}, \  \tilde G_n\!=\!\min\{G_n,M\}, \  m_M\!=\!\mathbb E[\tilde G_1].
\end{align}

Let $N(T)$ be the number of successful sub-packet transmissions in slots strictly before $T$. Since $v^\pi(\tau_n+j)\geq j-1$, for $1\leq j\leq\min\{\tau_{n+1},T\}-\tau_n$, the contribution of the first $\ell+1$ intervals satisfies
\begin{align}
    &\sum_{n=0}^{\min\{\ell,N(T)\}}\sum_{j=1}^{\min\{\tau_{n+1},T\}-\tau_n}(v^\pi(\tau_n+j)-b)\nonumber\\
    \geq&\sum_{n=0}^{\min\{\ell,N(T)\}}\sum_{j=1}^{\min\{\tau_{n+1},T\}-\tau_n}(j-1-b),\\
    \geq&-\sum_{n=0}^{\min\{\ell,N(T)\}}\sum_{j=0}^{\infty}(b-j)^+\geq-(\ell+1)\sum_{j=0}^{\infty}(b-j)^+.\label{ch11eq:206}
\end{align}
The last sum is finite since only the terms with $j<b$ are positive. 

Now, consider $\ell+1\leq n\leq N(T)$. If $n<N(T)$, all of the first $\tilde X_n$ slots of interval $n$ lie within the horizon. Thus, we have
\begin{align}
    &\sum_{j=1}^{\min\{X_n,T-\tau_n\}}(v^\pi(\tau_n+j)-b)\nonumber\\
    \geq&\sum_{j=1}^{\min\{\tilde X_n,T-\tau_n\}}\left(\sum_{i=n-\ell+1}^{n-1}\tilde X_i+j-b+\bm{1}_{\mathcal E_n}\tilde X_{n-\ell}\right),\label{ch11eq:j9}\\
    \geq&\sum_{j=1}^{\tilde X_n}\left(\sum_{i=n-\ell+1}^{n-1}\tilde X_i+j-b+\bm{1}_{\mathcal E_n}\tilde X_{n-\ell}\right)\nonumber\\ &\ \ -(\ell+1)M^2\bm{1}_{\{n=N(T)\}},\label{ch11eq:j10}\\
    \geq&\tilde X_n\sum_{i=n-\ell+1}^{n-1}\tilde X_i+\frac{\tilde X_n(\tilde X_n+1)}{2}-b\tilde X_n+\bm{1}_{\mathcal E_n}\tilde G_{n-\ell}\tilde G_n\nonumber\\
    &\ \ -(\ell+1)M^2\bm{1}_{\{n=N(T)\}}.\label{ch11eq:207}
\end{align}
Note that (\ref{ch11eq:j9}) follows as $\tilde{X}_i\leq X_i$, (\ref{ch11eq:j10}) follows as if $n=N(T)$, at most $M$ of the $\tilde{X}_n$ slots lie beyond $T$, since $\tilde{X}_n$ is bounded by $M$, and (\ref{ch11eq:207}) follows from the fact that $\tilde{X}_i\geq \tilde{G}_i$. Next, we aim to replace $\tilde{X}_n$ in (\ref{ch11eq:207}) with $\tilde{G}_n$. Now,
\begin{align}
    \sum_{n=\ell+1}^{N(T)}\sum_{i=n-\ell+1}^{n-1}\tilde X_i=&\sum_{j=1}^{\ell-1}\sum_{n=\ell+1-j}^{N(T)-j}\tilde X_n,\\
    \geq&\sum_{j=1}^{\ell-1}\left(\sum_{n=\ell+1}^{N(T)}\tilde X_n-jM\right),\\
    =&(\ell-1)\sum_{n=\ell+1}^{N(T)}\tilde X_n-M\frac{\ell(\ell-1)}{2}.\label{ch11eq:208}
\end{align}
Let $\beta_M=b-(\ell-1)m_M$. Note that $\beta_M\geq \frac{\delta}{r}>0$. Now,
\begin{align}
    &\sum_{t=1}^{T}(v^\pi(t)\!-\!b) \!=\!\sum_{n=0}^{N(T)}\sum_{j=1}^{\min\{\tau_{n+1},T\}-\tau_n}\!\!\!\!\!(v^\pi(\tau_n\!+\!j)\!-\!b),\\
    &=\sum_{n=0}^{\min\{\ell,N(T)\}}\sum_{j=1}^{\min\{\tau_{n+1},T\}-\tau_n}\!\!\!\!\!(v^\pi(\tau_n+j)-b)\nonumber\\
    &\ \ +\sum_{n=\ell+1}^{N(T)}\sum_{j=1}^{\min\{X_n,T-\tau_n\}}(v^\pi(\tau_n+j)-b),\\
    &\geq\sum_{n=\ell+1}^{N(T)}\Bigg(\tilde X_n\sum_{i=n-\ell+1}^{n-1}\tilde X_i+\frac{\tilde X_n(\tilde X_n+1)}{2}-b\tilde X_n\nonumber\\
    &\ \ +\!\bm{1}_{\mathcal E_n}\tilde G_{n\!-\!\ell}\tilde G_n\Bigg)\!-\!(\ell\!+\!1)\left(M^2+\sum_{j=0}^{\infty}(b\!-\!j)^+\right),\label{ch11eq:j17}\\
    &=\sum_{n=\ell+1}^{N(T)}\Bigg((\tilde X_n-m_M)\sum_{i=n-\ell+1}^{n-1}\tilde X_i+\frac{\tilde X_n(\tilde X_n+1)}{2}\nonumber\\
    &\ \ -b\tilde X_n+\bm{1}_{\mathcal E_n}\tilde G_{n-\ell}\tilde G_n\Bigg) +m_M\sum_{n=\ell+1}^{N(T)}\sum_{i=n-\ell+1}^{n-1}\nonumber\\
    &\ \ \ \tilde X_i-(\ell+1)\left(M^2+\sum_{j=0}^{\infty}(b-j)^+\right),\\
    &\geq \sum_{n=\ell+1}^{N(T)}\Bigg((\tilde X_n-m_M)\sum_{i=n-\ell+1}^{n-1}\tilde X_i+\frac{\tilde X_n(\tilde X_n+1)}{2}\nonumber\\
    &\ \ -\beta_M\tilde X_n+\bm{1}_{\mathcal E_n}\tilde G_{n-\ell}\tilde G_n\Bigg)-m_MM\frac{\ell(\ell-1)}{2}\nonumber\\
    &\ \ -(\ell+1)\left(M^2+\sum_{j=0}^{\infty}(b-j)^+\right).\label{ch11eq:209}
\end{align}
Note that, (\ref{ch11eq:j17}) follows from (\ref{ch11eq:206}) and (\ref{ch11eq:207}), and (\ref{ch11eq:209}) follows from the definition of $\beta_M$ and (\ref{ch11eq:208}). Note that,
\begin{align}
    &(\tilde X_n-m_M)\sum_{i=n-\ell+1}^{n-1}\tilde X_i+\frac{\tilde X_n(\tilde X_n+1)}{2}-\beta_M\tilde X_n\nonumber\\
    &=(\tilde G_n-m_M)\sum_{i=n-\ell+1}^{n-1}\tilde X_i+\frac{\tilde G_n(\tilde G_n+1)}{2}-\beta_M\tilde G_n\nonumber\\
    &\ \ +\sum_{j=\tilde G_n+1}^{\tilde X_n}\left(\sum_{i=n-\ell+1}^{n-1}\tilde X_i+j-\beta_M\right).\label{ch11eq:210}
\end{align}
Now, we find a lower bound on the last term in (\ref{ch11eq:210}). Using $\tilde X_i\geq\tilde G_i$, we have
\begin{align}
    &\sum_{j=\tilde G_n+1}^{\tilde X_n}\left(\sum_{i=n-\ell+1}^{n-1}\tilde X_i+j-\beta_M\right)\nonumber\\
    &\geq\sum_{j=\tilde G_n+1}^{\tilde X_n}\left(\sum_{i=n-\ell+1}^{n-1}\tilde G_i+j-\beta_M\right),\\
    &\geq-\sum_{j=\tilde G_n+1}^{\infty}\left(\beta_M-\sum_{i=n-\ell+1}^{n-1}\tilde G_i-j\right)^+,\\
    &\geq-\int_{\tilde G_n}^{\infty}\left(\beta_M-\sum_{i=n-\ell+1}^{n-1}\tilde G_i-x\right)^+\,dx,\\
    &=-\frac{1}{2}\left[\left(\beta_M-\sum_{i=n-\ell+1}^{n}\tilde G_i\right)^+\right]^2.\label{ch11eq:211}
\end{align}

\textit{Step 4: Taking expectations of the terms in (\ref{ch11eq:210}) and (\ref{ch11eq:211}).}

Note that, $N(T)\leq T-1$ and $\{n\leq N(T)\}=\{\tau_n<T\}$. Since the event $\{\tau_n<T\}$ and $\tilde{X}_{i}$, $n-\ell+1 \leq i\leq n-1$ are determined by $\mathcal F_n$, and $\tilde G_n$ is independent of $\mathcal F_n$, we have
\begin{align}
    &\mathbb E\left[\sum_{n=\ell+1}^{N(T)}(\tilde G_n-m_M)\sum_{i=n-\ell+1}^{n-1}\tilde X_i\right]
    =\sum_{n=\ell+1}^{T-1}\nonumber\\&\mathbb E\left[\bm{1}_{\{\tau_n<T\}}\sum_{i=n-\ell+1}^{n-1}\tilde X_i\,\mathbb E[\tilde G_n-m_M\mid\mathcal F_n]\right]=0.\label{ch11eq:212}
\end{align}
Similarly, using the independence of $\tilde G_n$ from $\{\tau_n<T\}$, we obtain 
\begin{align}
    &\mathbb E\left[\sum_{n=\ell+1}^{N(T)}\left(\frac{\tilde G_n(\tilde G_n+1)}{2}-\beta_M\tilde G_n\right)\right]\nonumber\\
    &=\sum_{n=\ell+1}^{T-1}\mathbb P(\tau_n<T)\left(\mathbb E\left[\frac{\tilde G_1(\tilde G_1+1)}{2}\right]-\beta_Mm_M\right),\\
    &=\left(\mathbb E\left[\frac{\tilde G_1(\tilde G_1+1)}{2}\right]-\beta_Mm_M\right)\mathbb E[(N(T)-\ell)^+],\\
    &\geq\left(\mathbb E\left[\frac{\tilde G_1(\tilde G_1+1)}{2}\right]-\beta_Mm_M\right)\mathbb E[N(T)]-\ell M^2.\label{ch11eq:213}
\end{align}
The last inequality follows since $\mathbb E[N(T)]-\mathbb E[(N(T)-\ell)^+]=\mathbb E[\min\{N(T),\ell\}]\leq\ell$ and the coefficient of $\mathbb E[(N(T)-\ell)^+]$ is at most $M^2$, as $\tilde G_1\leq M$ and $\beta_M>0$. Now,
\begin{align}
    &\frac{1}{2}\mathbb E\left[\sum_{n=\ell+1}^{N(T)}\left[\left(\beta_M-\sum_{i=n-\ell+1}^{n}\tilde G_i\right)^+\right]^2\right]\nonumber\\
    =&\frac{1}{2}\mathbb E\left[\sum_{k=2}^{N(T)-\ell+1}\left[\left(\beta_M-\sum_{i=k}^{k+\ell-1}\tilde G_i\right)^+\right]^2\right],\\
    \leq&\frac{1}{2}\mathbb E\left[\sum_{k=1}^{N(T)}\left[\left(\beta_M-\sum_{i=k}^{k+\ell-1}\tilde G_i\right)^+\right]^2\right],\\
    =&\frac{1}{2}\sum_{k=1}^{T-1}\mathbb P(\tau_k<T)\mathbb E\left[\left[\left(\beta_M-\sum_{i=1}^{\ell}\tilde G_i\right)^+\right]^2\right],\label{ch11eq:j30}\\
    =&\frac{\mathbb E[N(T)]}{2}\mathbb E\left[\left[\left(\beta_M-\sum_{i=1}^{\ell}\tilde G_i\right)^+\right]^2\right],\label{ch11eq:214}
\end{align}
where (\ref{ch11eq:j30}) follows from the independence of $\tilde G_k,\cdots,\tilde G_{k+\ell-1}$ from $\mathcal F_k$.

\textit{Step 5: Lower bounding the additional age due to $\mathcal E_n$.}

To lower bound the expectation of the term involving $\mathcal E_n$ in (\ref{ch11eq:209}), we first count the number of successes that do not result in a packet decoding. Using $\ell\geq2$, we have
\begin{align}
    \sum_{n=\ell+1}^{N(T)}\bm{1}_{\mathcal E_n}&\geq N(T)-\sum_{n=1}^{N(T)}\bm{1}_{\mathcal E_n^c}-\ell,\\
    &\geq N(T)-\left\lfloor\frac{N(T)}{\ell}\right\rfloor-\ell,\\&\geq\frac{N(T)}{2}-\ell-1.\label{ch11eq:215}
\end{align}
Let us consider a constant $h>0$. The following holds:
\begin{align}
    \bm{1}_{\mathcal E_n}\tilde G_{n-\ell}&=h\bm{1}_{\mathcal E_n}+\bm{1}_{\mathcal E_n}(\tilde G_{n-\ell}-h),\\
    &\geq h\bm{1}_{\mathcal E_n}-(h-\tilde G_{n-\ell})^+.\label{ch11eq:216}
\end{align}
Now,
\begin{align}
    \mathbb E\left[\sum_{n=\ell+1}^{N(T)}(h-\tilde G_{n-\ell})^+\right]=&\mathbb E\left[\sum_{i=1}^{(N(T)-\ell)^+}(h-\tilde G_i)^+\right],\\
    \leq&\mathbb E\left[\sum_{i=1}^{N(T)}(h-\tilde G_i)^+\right],\\
    =&\!\sum_{i=1}^{T-1}\mathbb E\left[\bm{1}_{\{\tau_i<\!T\}}(h\!-\!\tilde G_i)^+\right],\\
    =&\sum_{i=1}^{T-1}\!\!\mathbb P(\tau_i\!<\!T)\mathbb E[(h\!-\!\tilde G_1)^+],\label{ch11eq:j39}\\
    =&\mathbb E[N(T)]\mathbb E[(h-\tilde G_1)^+].\label{ch11eq:217}
\end{align}
In (\ref{ch11eq:j39}) we use that $\{\tau_i<T\}$ is measurable with respect to $\mathcal F_i$, whereas $\tilde G_i$ is independent of $\mathcal F_i$ and has the same distribution as $\tilde G_1$. Now,
 \begin{align}
    &\mathbb E\left[\sum_{n=\ell+1}^{N(T)}\bm{1}_{\mathcal E_n}\tilde G_{n-\ell}\tilde G_n\right]\nonumber\\
    &=\sum_{n=\ell+1}^{T-1}\mathbb E\left[\bm{1}_{\{\tau_n<T\}}\bm{1}_{\mathcal E_n}\tilde G_{n-\ell}\tilde G_n\right],\\
    &=\sum_{n=\ell+1}^{T-1}\mathbb E\left[\bm{1}_{\{\tau_n<T\}}\bm{1}_{\mathcal E_n}\tilde G_{n-\ell}\mathbb E[\tilde G_n\mid\mathcal F_n]\right],\label{ch11eq:j44}\\
    &=m_M\mathbb E\left[\sum_{n=\ell+1}^{N(T)}\bm{1}_{\mathcal E_n}\tilde G_{n-\ell}\right],\label{ch11eq:j45}\\
    &\geq \! m_M h\mathbb E\left[\sum_{n=\ell+1}^{N(T)}\bm{1}_{\mathcal E_n}\right]\!-\!m_M\mathbb E\left[\sum_{n=\ell+1}^{N(T)}(h-\tilde G_{n-\ell})^+\right],\label{ch11eq:j46}\\
    \geq &m_Mh\left(\frac{\mathbb E[N(T)]}{2}\!-\!\ell\!-\!1\right)-m_M\mathbb E[N(T)]\mathbb E[(h\!-\!\tilde G_1)^+],\label{ch11eq:j47}\\
    =&m_M\left(\frac{h}{2}\!-\!\mathbb E[(h\!-\!\tilde G_1)^+]\right)\mathbb E[N(T)]\!-\!m_Mh(\ell+1).\label{ch11eq:218}
\end{align}
In (\ref{ch11eq:j44}) we use that $\{\tau_n<T\}$, $\mathcal E_n$, and $\tilde G_{n-\ell}$ are measurable with respect to $\mathcal F_n$, (\ref{ch11eq:j46}) follows from (\ref{ch11eq:216}), and (\ref{ch11eq:j47}) follows from (\ref{ch11eq:215}) and (\ref{ch11eq:217}). 

Now, taking expectations in (\ref{ch11eq:209}) and using (\ref{ch11eq:210}), (\ref{ch11eq:211}), (\ref{ch11eq:212}), (\ref{ch11eq:213}), (\ref{ch11eq:214}), and (\ref{ch11eq:218}), we have
\begin{align}
    \mathbb E\left[\sum_{t=1}^{T}(v^\pi(t)-b)\right]\geq&L_M\mathbb E[N(T)]-C_M,\label{ch11eq:219}
\end{align}
where
\begin{align}
    L_M=&\mathbb E\left[\frac{\widetilde G_1(\widetilde G_1+1)}{2}\right]-\beta_Mm_M-\frac{1}{2}\mathbb E\Bigg[\Big[\Big(\beta_M \nonumber\\\ \ &-\sum_{i=1}^{\ell}\widetilde G_i\Big)^+\Big]^2\Bigg] +m_M\left(\frac{h}{2}-\mathbb E[(h-\widetilde G_1)^+]\right),\label{ch11eq:220}\\
    C_M=&(\ell+1)\left(M^2+\sum_{j=0}^{\infty}(b-j)^+\right)+m_MM\frac{\ell(\ell-1)}{2}\nonumber\\&\ \ +\ell M^2+m_Mh(\ell+1).\label{ch11eq:221}
\end{align}
Since $C_M$ is finite and independent of $T$, it remains to show that $L_M$ is positive for some finite $M\geq b$.

\textit{Step 6: Showing that $L_M$ is positive.}

By monotone convergence theorem, $m_M\rightarrow\mathbb E[G_1]=\frac{1}{r}$ and $\mathbb E[\frac{\tilde G_1(\widetilde G_1+1)}{2}]\rightarrow\mathbb E[\frac{G_1(G_1+1)}{2}]=\frac{1}{r^2}$. Thus, $\beta_M\rightarrow\frac{\delta}{r}$. Since $\left(\beta_M-\sum_{i=1}^{\ell}\widetilde G_i\right)^+$ and $(h-\widetilde G_1)^+$ in (\ref{ch11eq:220}) are bounded by $b$ and $h$, respectively, bounded convergence theorem gives
\begin{align}
    \lim_{M\rightarrow\infty}r^2L_M=&1-\delta-\frac{1}{2}\mathbb E\left[\left[\left(\delta-r\sum_{i=1}^{\ell}G_i\right)^+\right]^2\right]\nonumber\\
    &+\ \ \frac{rh}{2}-\mathbb E[(rh-rG_1)^+].\label{ch11eq:222}
\end{align}
Now, let $U_{i,k}$ be independent exponential random variables with rate one, independent of the $G_i$, and let $\Gamma_j=r\sum_{i=1}^{j}\sum_{k=1}^{G_i}U_{i,k}$. Therefore, $\Gamma_j$ has a gamma distribution with shape $j$ and rate $1$. Now, 
\begin{align}
    \mathbb E[\Gamma_j\mid G_1,\ldots,G_j]=r\sum_{i=1}^{j}\sum_{k=1}^{G_i}\mathbb E[U_{i,k}]=r\sum_{i=1}^{j}G_i.\label{ch11eq:j53}
\end{align}
Note that $(rh-x)^+$ is a convex function of $x$, thus from conditional Jensen's inequality and (\ref{ch11eq:j53}), we have
\begin{align}
    \mathbb E\left[\left(rh- r G_1\right)^+\right]&=\mathbb E\left[\left(rh- \mathbb E\left[\Gamma_1\,\middle|\, G_1\right]\right)^+\right],\\
    &\leq \mathbb E[(r h -\Gamma_1)^+],\label{ch11eq:224}\\
    &=rh-1+e^{-rh}.\label{ch11eq:225}
\end{align}
Using (\ref{ch11eq:225}), we lower bound the terms involving $h$ in (\ref{ch11eq:222}) as
\begin{align}
    \frac{rh}{2}-\mathbb E[(rh-rG_1)^+]\geq&1-\frac{rh}{2}-e^{-rh}.
\end{align}
We choose $h=\frac{\log 2}{r}$, which maximizes this lower bound and gives
\begin{align}\label{ch11eq:j58}
    \frac{rh}{2}-\mathbb E[(rh-rG_1)^+]\geq\frac{1-\log 2}{2}. 
\end{align}
Again using (\ref{ch11eq:j53}) and conditional Jensen's inequality, we get
\begin{align}
    &\frac{1}{2}\mathbb E\left[\left[\left(\delta-r\sum_{i=1}^{\ell}G_i\right)^+\right]^2\right]\leq\frac{1}{2}\mathbb E[((\delta-\Gamma_\ell)^+)^2],\\
    &\leq\frac{1}{2}\mathbb E[((\delta-\Gamma_2)^+)^2]=\frac{1}{2}\int_0^\delta(\delta-x)^2xe^{-x}\,dx.\label{ch11eq:226}
\end{align}
Now, from (\ref{ch11eq:222}), (\ref{ch11eq:j58}), and (\ref{ch11eq:226}), we get 
\begin{align}
    \lim_{M\rightarrow\infty}r^2L_M&\geq\frac{1-\log 2}{2}+1-\delta\nonumber\\ \ \ &-\frac{\delta^2-4\delta+6-(2\delta+6)e^{-\delta}}{2}.
\end{align}
Now, setting $\delta=1.11$, we get 
\begin{align}
    \lim_{M\rightarrow\infty}r^2L_M>0.
\end{align}
Thus, for $\delta=1.11$, there exists a finite integer $M\geq b$ for which $L_M>0$. Fixing such an $M$ and dividing (\ref{ch11eq:219}) by $T$, we obtain
\begin{align}
    \frac{1}{T}\sum_{t=1}^{T}\mathbb E[v^\pi(t)]\geq&b+\frac{L_M\mathbb E[N(T)]}{T}-\frac{C_M}{T},\\
    \geq&b-\frac{C_M}{T}.\label{ch11eq:228}
\end{align}
Now, taking the limit supremum in (\ref{ch11eq:228}), we get (\ref{ch11eq:204}).
\end{Proof}

\section{Proof of Theorem~\ref{chn11th:1}}\label{appen:ch11th:1}
\begin{Proof}
For simplicity of presentation, we give the proof for $\ell=2$. Let us consider a policy $\pi$, and two arbitrary states $s,s'\in{\mathcal{S}}$. Under policy $\pi$, we denote the number of elapsed slots until the system first reaches state $s'$ from state $s$ by $\tau_{s,s'}^\pi$. When $s=s'$, $\tau_{s',s'}^\pi$ is the first return time. Similarly, we denote the first passage traversing cost from state $s$ to state $s'$, including the slot in which $s'$ is reached, with $c_{s,s'}^{\pi}$. For example, consider that $s=(4,\infty,0,1)$ and $s'=(2,\infty,0,1)$, and consider the following sample path under a policy $\pi$, $s\rightarrow (5,1,1,1)\rightarrow s'$. Then, $c_{s,s'}^{\pi} = 4+5+2 =11$.   

Let $s'=(2,\infty,0,1)$. We divide the whole time horizon into blocks of two consecutive slots. Under policy $\pi_1$, if the battery has energy in the first slot of a block, the sampler samples a new packet and keeps it for both slots of the block. The sampler transmits one sub-packet of that packet in each slot in which the battery has energy. If the battery is empty in the first slot of a block, the sampler stays idle in both slots.

Consider two consecutive blocks. If energy arrives at the end of the last slot of the first block and at the end of both slots of the second block, and both transmissions in the second block succeed, then the system reaches $s'$ at the beginning of the next block. This event has probability $p^3q^2$ regardless of the state at the beginning of the first block. Therefore, by considering $k$ disjoint pairs of blocks, we have
\begin{align}\label{ch11eq:8}
    \mathbb P(\tau_{s,s'}^{\pi_1}>4k)\leq&(1-p^3q^2)^k,\quad k\geq1.
\end{align}
From (\ref{ch11eq:8}), the first two moments of $\tau_{s,s'}^{\pi_1}$ are finite for every $s\in\mathcal S$. Starting from state $s=(v_1,v_2,c,d)$, the age of the monitor in slot $t$ is at most $v_1+t-1$. Thus, 
\begin{align}\label{ch11eq:jn76}
    V_\alpha(s)<\infty, \quad 0<\alpha<1.
\end{align}
Now,
\begin{align}\label{ch11eq:j76}
    \mathbb E[c_{s,s'}^{\pi_1}]\!\leq\! v_1\left(\mathbb E[\tau_{s,s'}^{\pi_1}]\!+\!1\right)\!+\!\mathbb E\left[\frac{\tau_{s,s'}^{\pi_1}(\tau_{s,s'}^{\pi_1}\!+\!1)}{2}\right]\!<\!\infty.
\end{align}

Following $\pi_1$ for $\tau_{s,s'}^{\pi_1}$ slots and then following an optimal discounted policy gives
\begin{align}
    V_\alpha(s)\leq&\mathbb E[c_{s,s'}^{\pi_1}]+\mathbb E[\alpha^{\tau_{s,s'}^{\pi_1}}]V_\alpha(s'),\label{ch11eq:j77}\\
    \leq&\mathbb E[c_{s,s'}^{\pi_1}]+V_\alpha(s').\label{ch11eq:j78}
\end{align}
Taking $s=s'$ in (\ref{ch11eq:j77}) and using $\tau_{s',s'}^{\pi_1}\geq1$, we obtain $(1-\alpha)V_\alpha(s')\leq\mathbb E[c_{s',s'}^{\pi_1}]\triangleq L$.

For an arbitrary policy $\pi$, let $\sigma$ be the slot in which the monitor first decodes a packet sampled in slot $1$ or later. If no such packet is decoded, we take $\sigma=\infty$. For $t\leq\sigma$, the age of the monitor is $v_1+t-1$ if the initially available packet has yet to be decoded or the sampler started with no packet. If the initially available packet has been decoded, the age of the monitor is $v_2+t-1$. Thus, $C(s(t),a(t))\geq t$ for $t\leq\sigma$.

If $\sigma<\infty$, then in slot $\sigma+1$ there is no packet at the sampler and the age of the monitor is at least $2$. Fix the state $s(\sigma+1)$ and consider two copies of the system. The first copy starts in $s(\sigma+1)$ and follows an optimal discounted cost policy. The second copy starts in $s'$ and takes the action chosen by the first copy in each slot. In particular, the second copy idles whenever the first copy idles, even if its battery has energy. With the same energy arrivals and actions, the second copy always has at least as much energy as the first copy as it starts with a full battery. Using the same channel outcomes, both copies decode the same packets in the same slots. Moreover, as the initial age of the monitor for the second copy is $2$, we have
\begin{align}
    V_\alpha(s(\sigma+1))\geq V_\alpha(s').   \label{ch11eq:j79} 
\end{align}
Now,
\begin{align}
    V_\alpha^\pi(s)-V_\alpha(s')&\geq\mathbb E_\pi\left[\sum_{t=1}^{\sigma}\alpha^{t-1}C(s(t),a(t))\right]\nonumber\\&\ \ -(1-\mathbb E_\pi[\alpha^\sigma])V_\alpha(s'),\label{ch11eq:j80}\\
    &=\mathbb E_\pi\Big[\sum_{t=1}^{\sigma}\alpha^{t-1}\big(C(s(t),a(t))\nonumber\\& \ \ -(1-\alpha)V_\alpha(s')\big)\Big],\\
    &\geq-\sum_{t=1}^{\infty}(L-t)^+.\label{ch11eq:j83}
\end{align}
Note that, (\ref{ch11eq:j80}) follows from (\ref{ch11eq:j79}). Taking the infimum over $\pi$ gives a lower bound on $V_\alpha(s)-V_\alpha(s')$ that is uniform in $s$ and $\alpha$. Since each state-action pair has finitely many possible next states, from (\ref{ch11eq:j76}), we have
\begin{align}\label{ch11eq:j84}
    \sum_{u\in\mathcal S}P_a(s,u)\mathbb E[c_{u,s'}^{\pi_1}]<&\infty.
\end{align}
Thus, from (\ref{ch11eq:jn76}), (\ref{ch11eq:j78}), (\ref{ch11eq:j83}), and (\ref{ch11eq:j84}), we see that the conditions in \cite{sennott1989average} hold, which proves the theorem for $\ell=2$. The same argument applies for general $\ell$ with blocks of $\ell$ slots and reference state $s'=(\ell,\infty,0,1)$, replacing $4k$ by $2\ell k$ and $p^3q^2$ by $p^{\ell+1}q^\ell$ in (\ref{ch11eq:8}).
\end{Proof}

\section{Structural Properties of the Discounted Value Function}
\label{appen:ch11:discounted}
    \begin{observation}\label{obs:1}
    Consider any two arbitrary states $s=(v_1,v_2,c,1)$ and $s'=(v_1,v_2',c',1)$ in $\mathcal S$. Then, $V_{\alpha,n}(s;1) = V_{\alpha,n}(s';1)$ and $V_{\alpha}(s;1) = V_{\alpha}(s';1)$, where $v_{2}$ or/and $v_{2}'$ can be $\infty$ as well.
\end{observation}

In the next lemma, we study some monotonicity properties of the discounted value function.

\begin{lemma}\label{ch11lemma:2}
    For $0<\alpha<1$, $V_{\alpha}(s_{v_2,d}^{v_1,c})$ is an increasing function of $v_1$ as well as of $v_2$. Similarly, $V_{\alpha}(s_d^{v_1})$ is an increasing function of $v_1$ for fixed $d$. 
\end{lemma}
\begin{Proof}
For simplicity of presentation, we provide the proof for $\ell=2$. We first prove the lemma for $V_{\alpha,n}$ by mathematical induction and then use (\ref{ch11eq:limit}). Consider the case $c=d=1$, i.e., $s=s_{v_2,1}^{v_1,1}$,
\begin{align}
    V_{\alpha,1}(s_{v_2,1}^{v_1,1};a) = v_{1}, \quad a\in{\{0,1,2\}}.
\end{align}
Thus, $V_{\alpha,1}(s_{v_2,1}^{v_1,1}) = \min_{a} \{V_{\alpha,1}(s_{v_2,1}^{v_1,1};a)\} = v_{1}$, is an increasing function of $v_{1}$ as well as of $v_{2}$. Now, assume that the statement of this lemma holds for induction stage $n$. Now,
\begin{align}
    & V_{\alpha,n+1}(s_{v_2,1}^{v_1,1};0) = v_{1} + \alpha V_{\alpha,n}(s_{v_2+1,1}^{v_1+1,1}), \label{ch11eq:21} \\ & 
    V_{\alpha,n+1}(s_{v_2,1}^{v_1,1};1) = v_{1}+\alpha \big(p q V_{\alpha,n}(s_{1,1}^{v_1+1,1})+ p(1-q) \nonumber\\& V_{\alpha,n}(s_{1,1}^{v_1+1,0}) + (1-p)q V_{\alpha,n}(s_{1,0}^{v_1+1,1})+ (1-p)(1-q)\nonumber\\& V_{\alpha,n}(s_{1,0}^{v_1+1,0})\big), \label{ch11eq:22} \\ & V_{\alpha,n+1}(s_{v_2,1}^{v_1,1};2) = v_{1} + \alpha \big(p q V_{\alpha,n}(s_1^{v_2+1}) + p(1-q) \nonumber\\& V_{\alpha,n}(s_{v_2+1,1}^{v_1+1,1})+ (1-p)qV_{\alpha,n}(s_0^{v_2+1}) + (1-p)(1-q)\nonumber\\& V_{\alpha,n}(s_{v_2+1,0}^{v_1+1,1})\big)\label{ch11eq:23}.
\end{align}
From induction stage $n$ and from (\ref{ch11eq:21}), (\ref{ch11eq:22}) and (\ref{ch11eq:23}), we say that $V_{\alpha,n+1}(s;a)$, $a\in{\{0,1,2\}}$ is an increasing function of $v_{1}$ as well as of $v_{2}$, thus this is also true for the function $V_{\alpha,n+1}(s) = \min_{a} V_{\alpha,n+1}(s;a)$. The same argument applies to the other values of $c$ and $d$ and to state $s_{d}^{v_1}$.
\end{Proof}
In the next lemma, we continue to study some properties of the discounted value function.
\begin{lemma}\label{ch11lemma:ult}
    For state $s_{v_1,d}^{v_1,c}, s_{v_2,1}^{v_1,c} \in\mathcal{S}$ the following holds:
    \begin{align}
        V_\alpha(s_{v_1,d}^{v_1,c})=&V_\alpha(s_d^{v_1}),\label{ch11eq:24}\\
        V_\alpha(s_{v_2,0}^{v_1,c})\geq&V_\alpha(s_{v_2,1}^{v_1,c}),\label{ch11eq:26}\\
        V_\alpha(s_0^{v_1})\geq&V_\alpha(s_1^{v_1}),\label{ch11eq:neo27}.
    \end{align}
    Moreover, the following inequality holds for $c\leq\ell-2$,
    \begin{align}
        V_\alpha(s_{v_2,d}^{v_1,c})\geq&V_\alpha(s_{v_2,d}^{v_1,c+1}),\label{ch11eq:25}
    \end{align}
\end{lemma}
\begin{Proof}
For simplicity of presentation, we provide the proof for $\ell=2$. We first prove (\ref{ch11eq:24})-(\ref{ch11eq:25}) for $V_{\alpha,n}$ by mathematical induction on $n$. Then, from (\ref{ch11eq:limit}), we get the statement of the lemma. For $n=1$, we have
\begin{align}
    V_{\alpha,1}(s_{v_2,d}^{v_1,c})=&V_{\alpha,1}(s_d^{v_1})=v_1.
\end{align}
Thus, the lemma holds for $n=1$. Now, assume that the lemma holds for $V_{\alpha,n}$ for all states. First, we consider $c=d=1$, , i.e., $s=s_{v_1,1}^{v_1,1}$, 
\begin{align}
        &V_{\alpha,n+1}(s_{v_1,1}^{v_1,1};0) = v_{1} + \alpha V_{\alpha,n}(s_{v_1+1,1}^{v_1+1,1})\label{ch11eq:28}. \\  
        &V_{\alpha,n+1}(s_1^{v_1};0) = v_{1} + \alpha V_{\alpha,n}(s_1^{v_1+1})\label{ch11eq:29}. 
\end{align}
Thus, from the induction stage $n$, (\ref{ch11eq:28}) and (\ref{ch11eq:29}) we have $V_{\alpha,n+1}(s_{v_1,1}^{v_1,1};0) = V_{\alpha,n+1}(s_1^{v_1};0)$. From Observation~\ref{obs:1}, we say that $V_{\alpha,n+1}(s_{v_1,1}^{v_1,1};1) = V_{\alpha,n+1}(s_1^{v_1};1)$. Now, we show that $V_{\alpha,n+1}(s_1^{v_1};0)\leq V_{\alpha,n+1}(s_{v_1,1}^{v_1,1};2)$, and as we have already shown that $V_{\alpha,n+1}(s;0) = V_{\alpha,n+1}(s_1^{v_1};0)$, we will not consider action $a=2$ for state $s$, i.e.,
\begin{align}\label{ch11eq:31}
    V_{\alpha,n+1}(s_{v_1,1}^{v_1,1}) = \min_{a\in{\{0,1\}}} V_{\alpha,n+1}(s_{v_1,1}^{v_1,1};a).
\end{align}
First, note that,
\begin{align}\label{ch11eq:32}
    V_{\alpha,n+1}(s_{v_1,1}^{v_1,1};2) \!=\! &v_{1} \!+\! \alpha \big(p q V_{\alpha,n}(s_1^{v_1\!+\!1} ) \!+\! (1\!-\!p)q V_{\alpha,n}(s_0^{v_1\!+\!1}) \nonumber\\&+(1-p)(1-q)V_{\alpha,n}(s_{v_1+1,0}^{v_1+1,1}) \nonumber\\&  + p (1\!-\!q) V_{\alpha,n}(s_{v_1+1,1}^{v_1+1,1}).
\end{align}
From the induction stage $n$, we have
\begin{align}
    V_{\alpha,n}(s_0^{v_1+1}) &\geq V_{\alpha,n}(s_1^{v_1+1})\label{ch11eq:33}, \\ V_{\alpha,n}(s_{v_1+1,1}^{v_1+1,1}) &= V_{\alpha,n}(s_1^{v_1+1})\label{ch11eq:34}, \\ V_{\alpha,n}(s_{v_1+1,0}^{v_1+1,1})&=V_{\alpha,n}(s_0^{v_1+1})\geq V_{\alpha,n}(s_1^{v_1+1}).\label{ch11eq:35}
\end{align}
From (\ref{ch11eq:29}) and (\ref{ch11eq:32})-(\ref{ch11eq:35}), we have $V_{\alpha,n+1}(s_1^{v_1};0)\leq V_{\alpha,n+1}(s_{v_1,1}^{v_1,1};2)$. Thus, from (\ref{ch11eq:28}), (\ref{ch11eq:29}), (\ref{ch11eq:31}), (\ref{ch11eq:34}), and Observation~\ref{obs:1}, we have $V_{\alpha,n+1}(s)=V_{\alpha,n+1}(s_1^{v_1})$.
    
Now, we consider $c=0$ and $d=1$,
\begin{align}
    V_{\alpha,n+1}(s_{v_1,1}^{v_1,0};0) &= v_{1} + \alpha V_{\alpha,n}(s_{v_1+1,1}^{v_1+1,0})\label{ch11eq:36}, \\ 
    V_{\alpha,n+1}(s_1^{v_1};0) &= v_{1} + \alpha V_{\alpha,n}(s_1^{v_1+1})\label{ch11eq:37}.
\end{align}
From the induction stage $n$, (\ref{ch11eq:36}) and (\ref{ch11eq:37}), we have $V_{\alpha,n+1}(s_{v_1,1}^{v_1,0};0) = V_{\alpha,n+1}(s_1^{v_1};0)$. Again from Observation~\ref{obs:1}, we have $V_{\alpha,n+1}(s_{v_1,1}^{v_1,0};1) = V_{\alpha,n+1}(s_1^{v_1};1)$. Now, again we show that, $V_{\alpha,n+1}(s_{v_1,1}^{v_1,0};2)\geq V_{\alpha,n+1}(s_1^{v_1};0)$ and as $V_{\alpha,n+1}(s_{v_1,1}^{v_1,0};0)=V_{\alpha,n+1}(s_1^{v_1};0)$, we do not consider action $a=2$ for state $s_{v_1,1}^{v_1,0}$
\begin{align}\label{ch11eq:38}
    & V_{\alpha,n\!+\!1}(s_{v_1,1}^{v_1,0};\!2) \!\!=\! v_{1} \!\!+\! \alpha\big(p qV_{\alpha,n}(s_{v_1\!+\!1,1}^{v_1\!+\!1,1}) \!+\! (1\!\!-\!p) q V_{\!\alpha,n}(s_{v_1\!+\!1,0}^{v_1\!+\!1,1})\nonumber \\& + p(1-q)  V_{\alpha,n}(s_{v_1+1,1}^{v_1+1,0})+ (1-p) (1-q) V_{\alpha,n}(s_{v_1+1,0}^{v_1+1,0}) \big).
\end{align}
Now, with the induction stage $n$, we have
\begin{align}
    &V_{\alpha,n}(s_{v_1+1,1}^{v_1+1,0}) = V_{\alpha,n}(s_1^{v_1+1})\label{ch11eq:39},\\ & V_{\alpha,n}(s_{v_1+1,0}^{v_1+1,0}) = V_{\alpha,n}(s_0^{v_1+1}) \geq V_{\alpha,n}(s_1^{v_1+1}) \label{ch11eq:40}.
\end{align}
From (\ref{ch11eq:36})-(\ref{ch11eq:40}), we have 
\begin{align}
    V_{\alpha,n+1}(s_{v_1,1}^{v_1,0};2)\geq V_{\alpha,n+1}(s_{v_1,1}^{v_1,0};0).
\end{align}
Thus, we have $V_{\alpha,n+1}(s_{v_1,1}^{v_1,0}) = V_{\alpha,n+1}(s_1^{v_1}) $. 

Now, we consider $c=d=0$. For both $s_{v_1,0}^{v_1,0}$ and $s_0^{v_1}$, only $a=0$ is feasible. Thus,
\begin{align}
    & V_{\alpha,n+1}(s_{v_1,0}^{v_1,0}) = v_{1} +\alpha\big(pV_{\alpha,n}(s_{v_1+1,1}^{v_1+1,0}) \nonumber\\&\ \ + (1-p) V_{\alpha,n}(s_{v_1+1,0}^{v_1+1,0})\big), \label{ch11eq:41} \\
    & V_{\alpha,n+1}(s_0^{v_1}) = v_{1} + \alpha \big(p V_{\alpha,n}(s_1^{v_1+1}) \nonumber\\&\ \ + (1-p) V_{\alpha,n}(s_0^{v_1+1})\big).\label{ch11eq:42}
\end{align}
From (\ref{ch11eq:39}), (\ref{ch11eq:40}), (\ref{ch11eq:41}) and (\ref{ch11eq:42}),  we have $V_{\alpha,n+1}(s) = V_{\alpha,n+1}(s_0^{v_1})$. Finally, we consider $c=1$ and $d=0$, again for both states only action $a=0$ is feasible. Thus,
\begin{align}
    & V_{\alpha,n+1}(s_{v_1,0}^{v_1,1}) = v_{1} +\alpha\big(pV_{\alpha,n}(s_{v_1+1,1}^{v_1+1,1}) \nonumber\\&+ (1-p) V_{\alpha,n}(s_{v_1+1,0}^{v_1+1,1})\big), \label{ch11eq:43} \\
    & V_{\alpha,n+1}(s_0^{v_1}) = v_{1} + \alpha \big(p V_{\alpha,n}(s_1^{v_1+1})\nonumber\\& + (1-p) V_{\alpha,n}(s_0^{v_1+1})\big).\label{ch11eq:44}
\end{align}
From the induction stage $n$, we say that,
\begin{align}\label{ch11eq:45}
        V_{\alpha,n}(s_{v_1+1,0}^{v_1+1,1}) = V_{\alpha,n}(s_0^{v_1+1}).
\end{align}
From (\ref{ch11eq:34}), (\ref{ch11eq:43}), (\ref{ch11eq:44}) and (\ref{ch11eq:45}), we have $V_{\alpha,n+1}(s_{v_1,0}^{v_1,1}) = V_{\alpha,n+1}(s_0^{v_1})$, which completes the proof of (\ref{ch11eq:24}) for $\ell=2$. For general $\ell$, we use the induction hypothesis for (\ref{ch11eq:24}) for every $c$. Following the same argument as for $\ell=2$, we obtain (\ref{ch11eq:24}) for $V_{\alpha,n+1}$. Now, we prove that (\ref{ch11eq:25}) holds for $d=1$, for induction stage $n+1$,
\begin{align}
    &V_{\alpha,n+1}(s_{v_2,1}^{v_1,0};0) = v_{1}+ \alpha V_{\alpha,n}(s_{v_2+1,1}^{v_1+1,0})\label{ch11eq:neo47},\\&V_{\alpha,n+1}(s_{v_2,1}^{v_1,1};0)  = v_{1} +\alpha V_{\alpha,n}(s_{v_2+1,1}^{v_1+1,1})\label{ch11eq:neo48}. 
\end{align}
    From the $n$th induction stage of (\ref{ch11eq:25}), (\ref{ch11eq:neo47}) and (\ref{ch11eq:neo48}), we have
    \begin{align}\label{ch11eq:neo49}
         V_{\alpha,n+1}(s_{v_2,1}^{v_1,0};0)\geq&V_{\alpha,n+1}(s_{v_2,1}^{v_1,1};0).
    \end{align}
From Observation~\ref{obs:1}, we have
\begin{align}\label{ch11eq:neo50}
    V_{\alpha,n+1}(s_{v_2,1}^{v_1,0};1)= V_{\alpha,n+1}(s_{v_2,1}^{v_1,1};1).
\end{align} 
Now,
\begin{align}
    &V_{\alpha,n+1}(s_{v_2,1}^{v_1,0};2) = v_{1} + \alpha\big( p q V_{\alpha,n}(s_{v_2+1,1}^{v_1+1,1}) + p (1-q) \nonumber\\& V_{\alpha,n}(s_{v_2+1,1}^{v_1+1,0}) + (1-p) q V_{\alpha,n}(s_{v_2+1,0}^{v_1+1,1}) \nonumber\\&+ (1-p)(1-q) V_{\alpha,n}(s_{v_2+1,0}^{v_1+1,0})\big)\label{ch11eq:neo51}, \\ &V_{\alpha,n+1}(s_{v_2,1}^{v_1,1};2) = v_{1} + \alpha \big(p q V_{\alpha,n}(s_1^{v_2+1}) + p (1-q) \nonumber\\&V_{\alpha,n}(s_{v_2+1,1}^{v_1+1,1}) + (1-p) q V_{\alpha,n}(s_0^{v_2+1}) \nonumber\\&+ (1-p)(1-q)V_{\alpha,n}(s_{v_2+1,0}^{v_1+1,1})\big)\label{ch11eq:neo52}.
\end{align}
From the induction stage $n$, we have
\begin{align}\label{ch11eq:50}
V_{\alpha,n}(s_1^{v_2+1}) = V_{\alpha,n}(s_{v_2+1,1}^{v_2+1,1}).
\end{align}
Now, from (\ref{ch11eq:50}) and Lemma~\ref{ch11lemma:2}, we have
\begin{align}\label{ch11eq:neo54}
    V_{\alpha,n}(s_{v_2+1,1}^{v_1+1,1}) \geq V_{\alpha,n}(s_1^{v_2+1}).
\end{align}
Now, from the $n$th induction stage of (\ref{ch11eq:25}), we have
\begin{align}\label{ch11eq:neo55}
    V_{\alpha,n}(s_{v_2+1,1}^{v_1+1,0})\geq V_{\alpha,n}(s_{v_2+1,1}^{v_1+1,1}).
\end{align}
From the $n$th induction stage of (\ref{ch11eq:24}), we have
\begin{align}\label{ch11eq:53}
    V_{\alpha,n}(s_0^{v_2+1}) = V_{\alpha,n}(s_{v_2+1,0}^{v_2+1,1}).
\end{align}
Now, from (\ref{ch11eq:53}) and Lemma~\ref{ch11lemma:2}, we have
\begin{align}\label{ch11eq:neo57}
    V_{\alpha,n}(s_{v_2+1,0}^{v_1+1,1}) \geq V_{\alpha,n}(s_0^{v_2+1}).
\end{align}
From the $n$th induction stage of (\ref{ch11eq:25}), we have
\begin{align}\label{ch11eq:neo58}
    V_{\alpha,n}(s_{v_2+1,0}^{v_1+1,0}) \geq  V_{\alpha,n}(s_{v_2+1,0}^{v_1+1,1}).
\end{align}
From (\ref{ch11eq:neo51}), (\ref{ch11eq:neo52}), (\ref{ch11eq:neo54}), (\ref{ch11eq:neo55}), (\ref{ch11eq:neo57}) and (\ref{ch11eq:neo58}), we have $V_{\alpha,n+1}(s_{v_2,1}^{v_1,0};2) \geq V_{\alpha,n+1}(s_{v_2,1}^{v_1,1};2)$, together with (\ref{ch11eq:neo49}) and (\ref{ch11eq:neo50}), we have $V_{\alpha,n+1}(s_{v_2,1}^{v_1,0}) \geq V_{\alpha,n+1}(s_{v_2,1}^{v_1,1})$. 

Now, we show that (\ref{ch11eq:25}) holds for $d=0$, for the induction stage $n+1$. From (\ref{ch11eq:neo59}), (\ref{ch11eq:64}), the $n$th induction stage of (\ref{ch11eq:25}) and the $n$th induction stage of (\ref{ch11eq:25}), we have $V_{\alpha,n+1}(s_{v_2,0}^{v_1,0}) \geq V_{\alpha,n+1}(s_{v_2,0}^{v_1,1})$. 

For general $\ell$, we use the induction hypothesis for (\ref{ch11eq:25}) for every adjacent pair $c,c+1$. If $c<\ell-2$, a successful transmission under $a=2$ gives $c+1$ and $c+2$ received sub-packets in the two next states, respectively, thus, the induction hypothesis applies. The remaining comparisons follow by the same argument as for $\ell=2$.

Now, we prove (\ref{ch11eq:26}) at iteration $n+1$ for $c=1$. Note that, $a=0$ is the only feasible action in state $s_{v_2,0}^{v_1,1}$, 
\begin{align}
    V_{\alpha,n+1}(s_{v_2,0}^{v_1,1}) &\!=\! v_{1} + \alpha \big(p  V_{\alpha,n}(s_{v_2+1,1}^{v_1+1,1}) \nonumber\\&\ \ + (1-p) V_{\alpha,n}(s_{v_2+1,0}^{v_1+1,1})\big)\label{ch11eq:neo59}, \\V_{\alpha,n+1}(s_{v_2,1}^{v_1,1};0) &\!=\! v_{1} + \alpha V_{\alpha,n}(s_{v_2+1,1}^{v_1+1,1}).
\end{align}
From the $n$th induction stage of (\ref{ch11eq:26}), we have
\begin{align}
    V_{\alpha,n+1}(s_{v_2,0}^{v_1,1})  &\geq V_{\alpha,n+1}(s_{v_2,1}^{v_1,1};0), \\&\geq \min_{a\{0,1,2\}} V_{\alpha,n+1}(s_{v_2,1}^{v_1,1};a), \\&= V_{\alpha,n+1}(s_{v_2,1}^{v_1,1}).
\end{align}
Next, we prove (\ref{ch11eq:26}) for $c=0$. Note that, $a=0$ is the only feasible action in state $s_{v_2,0}^{v_1,0}$,
\begin{align}
     V_{\alpha,n+1}(s_{v_2,0}^{v_1,0}) =& v_{1}+\alpha \big(p V_{\alpha,n}(s_{v_2+1,1}^{v_1+1,0}) \nonumber\\&+ (1-p) V_{\alpha,n}(s_{v_2+1,0}^{v_1+1,0})\big)\label{ch11eq:64}, \\ V_{\alpha,n+1}(s_{v_2,1}^{v_1,0};0)=& v_{1} + \alpha V_{\alpha,n}(s_{v_2+1,1}^{v_1+1,0}).
\end{align}
From the $n$th induction stage of (\ref{ch11eq:26}), we have $V_{\alpha,n}(s_{v_2+1,0}^{v_1+1,0})\geq V_{\alpha,n}(s_{v_2+1,1}^{v_1+1,0})$. Thus, 
\begin{align}
    V_{\alpha,n+1}(s_{v_2,0}^{v_1,0}) &\geq V_{\alpha,n+1}(s_{v_2,1}^{v_1,0};0), \\ &\geq \min_{a\in{\{0,1,2\}}} V_{\alpha,n+1}(s_{v_2,1}^{v_1,0};a), \\& = V_{\alpha,n+1}(s_{v_2,1}^{v_1,0}).
\end{align}
For general $\ell$, the same argument gives (\ref{ch11eq:26}) at iteration $n+1$ for every $c$. 

Now, we show (\ref{ch11eq:neo27}). From the induction hypothesis, we have
\begin{align}
    V_{\alpha,n+1}(s_0^{v_1})&=v_1+\alpha\big(pV_{\alpha,n}(s_1^{v_1+1}) \nonumber\\&\ \ +(1-p)V_{\alpha,n}(s_0^{v_1+1})\big),\\
    &\geq v_1+\alpha V_{\alpha,n}(s_1^{v_1+1}),\\
    &=V_{\alpha,n+1}(s_1^{v_1};0),\\
    &\geq V_{\alpha,n+1}(s_1^{v_1}).
\end{align}
For general $\ell$, the same argument gives (\ref{ch11eq:neo27}) at iteration $n+1$.
\end{Proof}

In the next lemma, we show that if no first sub-packet of a sampled packet is delivered to the monitor, then continuing transmission of that packet is not optimal for the sampler.

\begin{lemma}\label{ch11lemma:3}
    For state $s_{v_2,1}^{v_1,0}$ action $a=2$, can be omitted to find an optimal action, i.e., either action $a=2$ is not an optimal action or there exists another action which is as good as action $a=2$.
\end{lemma}
\begin{Proof}
We first show that action $a=2$ can be omitted from the minimization defining $V_\alpha(s_{v_2,1}^{v_1,0})$. Then, letting $\alpha\rightarrow 1$ and following the argument of \cite{sennott1989average}, we obtain the statement of the lemma. Now,
\begin{align}
   & \!\!\!V_{\alpha}(s_{v_2,1}^{v_1,0};2) = v_{1}+\alpha\big(p q V_{\alpha}(s_{v_2+1,1}^{v_1+1,1}) + p (1-q) V_{\alpha}(s_{v_2+1,1}^{v_1+1,0})\nonumber\\& + (1\!-\!p)q V_{\alpha}(s_{v_2+1,0}^{v_1+1,1}) \!+\! (1-p)(1-q)V_{\alpha}(s_{v_2+1,0}^{v_1+1,0})\big),\label{ch11eq:70} \\ 
   &\!\!\!V_{\alpha}(s_{v_2,1}^{v_1,0};1) = v_{1} + \alpha\big(p q V_{\alpha}(s_{1,1}^{v_1+1,1})\!+\!p(1\!-\!q)V_{\alpha}(s_{1,1}^{v_1+1,0}) \nonumber\\&+ (1\!-\!p)q V_{\alpha}(s_{1,0}^{v_1+1,1}) + (1\!-\!p)(1\!-\!q)V_{\alpha}(s_{1,0}^{v_1+1,0})\big)\label{ch11eq:71}.
\end{align}
From Lemma~\ref{ch11lemma:2}, for $c,d\in\{0,1\}$, we have
\begin{align}\label{ch11eq:72}
    V_{\alpha}(s_{v_2+1,d}^{v_1+1,c})\geq&V_{\alpha}(s_{1,d}^{v_1+1,c}).
\end{align}
Thus from (\ref{ch11eq:70}), (\ref{ch11eq:71}), and (\ref{ch11eq:72}), we have
\begin{align}
    V_{\alpha}(s_{v_2,1}^{v_1,0};2) \geq V_{\alpha}(s_{v_2,1}^{v_1,0};1).
\end{align}
\end{Proof}

From Lemma~\ref{ch11lemma:3}, we know that for a state $s_{v_2,1}^{v_1,0}$, we can find an optimal action between actions $a=1$ and $a=0$. In the next lemma, we show that an optimal action between actions $a=1$ and $a=0$, for state $s_{v_2,1}^{v_1,0}$, depends on the age of the monitor $v_{1}$ and is independent of the age of the packet $v_{2}$.

\begin{lemma}\label{ch11lemma:4}
    If action $a=1$ ($a=0$) is an optimal action for a state $s_{v_2,1}^{v_1,0}$, then for any other state $s_{v_2',1}^{v_1,0}$, action $a=1$ ($a=0$) is also optimal. Moreover,
    \begin{align}
        V_{\alpha}(s_{v_2,1}^{v_1,0}) = V_{\alpha}(s_{v_2',1}^{v_1,0})\label{ch11eq:67}.
    \end{align}
    \end{lemma}
\begin{Proof}
 We first show by mathematical induction that for all $n\in{\mathbb{N}}$ the following holds, 
\begin{align}\label{ch11eq:68}
    V_{\alpha,n}(s_{v_2,1}^{v_1,0};a)=&V_{\alpha,n}(s_{v_2',1}^{v_1,0};a),\quad a\in\{0,1\}.
\end{align}
For $n=1$, (\ref{ch11eq:68}) holds immediately. Let us assume that $(\ref{ch11eq:68})$ holds for induction stage $n$. Thus, we have
\begin{align}
    \min_{a\in{\{0,1\}}}\!\!V_{\alpha,n}(s_{v_2,1}^{v_1,0};a) &= \min_{a\in{\{0,1\}}} V_{\alpha,n}(s_{v_2',1}^{v_1,0};a),\\ V_{\alpha,n}(s_{v_2,1}^{v_1,0}) &= V_{\alpha,n}(s_{v_2',1}^{v_1,0})\label{ch11eq:neo72},
\end{align}
where (\ref{ch11eq:neo72}) follows from Lemma~\ref{ch11lemma:3}. Now, from Observation~\ref{obs:1}, we have
\begin{align}
    V_{\alpha,n+1}(s_{v_2,1}^{v_1,0};1) = V_{\alpha,n+1}(s_{v_2',1}^{v_1,0};1)\label{ch11eq:neo73}.
\end{align}
Now,
\begin{align}
    V_{\alpha,n+1}(s_{v_2,1}^{v_1,0};0) = v_{1} + \alpha V_{\alpha,n}(s_{v_2+1,1}^{v_1+1,0})\label{ch11eq:74}, \\ V_{\alpha,n+1}(s_{v_2',1}^{v_1,0};0) = v_{1} + \alpha V_{\alpha,n}(s_{v_2'+1,1}^{v_1+1,0})\label{ch11eq:75}.
\end{align}
From (\ref{ch11eq:neo72}), (\ref{ch11eq:neo73}), (\ref{ch11eq:74}) and (\ref{ch11eq:75}), we have (\ref{ch11eq:68}) for the induction stage $n+1$.

Now, from (\ref{ch11eq:limit}) we have
\begin{align}\label{ch11eq:69}
    V_{\alpha}(s_{v_2,1}^{v_1,0};a) = V_{\alpha}(s_{v_2',1}^{v_1,0};a), \ a\in{\{0,1\}}.
\end{align}
Thus, from Lemma~\ref{ch11lemma:3}, we have (\ref{ch11eq:67}). From (\ref{ch11eq:69}), we have
\begin{align}
    \argmin_{a\in{\{0,1\}}} V_{\alpha}(s_{v_2,1}^{v_1,0};a) = \argmin_{a\in{\{0,1\}}} V_{\alpha}(s_{v_2',1}^{v_1,0};a).
\end{align}
Now, taking a limit on $\alpha\rightarrow 1$ and following similar arguments of \cite{sennott1989average}, we have the statement of this lemma.
\end{Proof}
\begin{corollary}\label{ch11corr:1}
    For $0<\alpha<1$, $n\in{\mathbb{N}}$, the following relation holds,
    \begin{align}\label{ch11eq:77}
        V_{\alpha,n}(s_{v_2,0}^{v_1,0}) = V_{\alpha,n}(s_0^{v_1}).
    \end{align}
\end{corollary}
\begin{Proof}
We prove this corollary by mathematical induction on $n$. For $n=1$, (\ref{ch11eq:77}) holds immediately. We assume that (\ref{ch11eq:77}) holds for induction step $n$. Now,
\begin{align}
       V_{\alpha,n+1}(s_{v_2,0}^{v_1,0}) =& v_{1}+ \alpha\big(p V_{\alpha,n}(s_{v_2+1,1}^{v_1+1,0}) \nonumber\\&+ (1-p)V_{\alpha,n}(s_{v_2+1,0}^{v_1+1,0})\big),\label{ch11eq:78} \\ V_{\alpha,n+1}(s_0^{v_1}) =& v_{1} + \alpha \big(p V_{\alpha,n}(s_1^{v_1+1}) \nonumber\\&+ (1-p) V_{\alpha,n}(s_0^{v_1+1})\big). \label{ch11eq:79}
\end{align}
From (\ref{ch11eq:neo72}), and the finite-iteration form of (\ref{ch11eq:24}), we have $V_{\alpha,n}(s_{v_2+1,1}^{v_1+1,0}) = V_{\alpha,n}(s_1^{v_1+1})$. From the $n$th induction step of (\ref{ch11eq:77}), we have $V_{\alpha,n}(s_{v_2+1,0}^{v_1+1,0}) = V_{\alpha,n}(s_0^{v_1+1})$. Thus, from (\ref{ch11eq:78}) and (\ref{ch11eq:79}), we have the $(n+1)$th induction step of (\ref{ch11eq:77}).
\end{Proof}

In the next lemma, we study a structural property of the discounted value function, which will be useful to prove a structural property of an optimal policy.
  
\begin{lemma}\label{ch11lemma:5}
    For $n\geq2$, $\ell=2$, and $v_1>v_2$, if action $a=0$ is as good as or better than action $a=2$ for $V_{\alpha,n}(s_{v_2,1}^{v_1,1})$, then action $a=2$ cannot be optimal for $V_{\alpha,n-1}(s_{v_2+1,1}^{v_1+1,1})$. Moreover, for any $n\geq 2$, $\ell\geq2$, and $c\in\{0,\ldots,\ell-1\}$, if
    \begin{align}\label{ch11eq:j85}
        V_{\alpha,n}(s_{v_2,1}^{v_1,c};0)\leq&V_{\alpha,n}(s_{v_2,1}^{v_1,c};2),
    \end{align}
    then an optimal action at iteration $n-1$ for state $s_{v_2+1,1}^{v_1+1,c}$ can be chosen from $\{0,1\}$, i.e.,
    \begin{align}\label{ch11eq:j86}
        V_{\alpha,n-1}(s_{v_2+1,1}^{v_1+1,c})=&\min_{a\in\{0,1\}}V_{\alpha,n-1}(s_{v_2+1,1}^{v_1+1,c};a).
    \end{align}
\end{lemma}

\begin{Proof}
We first prove the statement for $\ell=2$ and $v_1>v_2$ by contradiction. Thus, we assume that
\begin{align}\label{ch11eq:81}
    V_{\alpha,n}(s_{v_2,1}^{v_1,1};2) \geq V_{\alpha,n}(s_{v_2,1}^{v_1,1};0).
\end{align}
However,
\begin{align}\label{ch11eq:82}
    V_{\alpha,n\!-\!1}(s_{v_2\!+\!1,1}^{v_1\!+\!1,1};2) \leq V_{\alpha,n\!-\!1}(s_{v_2\!+\!1,1}^{v_1\!+\!1,1};a), \ \  a\in{\{0,1\}}.
\end{align}
If we expand both sides of (\ref{ch11eq:81}), we get,  
\begin{align}\label{ch11eq:83}
    & p q V_{\alpha,n-1}(s_1^{v_2+1}) + (1-p) q V_{\alpha,n-1}(s_0^{v_2+1}) + (1-p) (1-q)\nonumber\\&V_{\alpha,n-1} (s_{v_2+1,0}^{v_1+1,1}) \geq (1- p (1-q)) V_{\alpha,n-1}(s_{v_2+1,1}^{v_1+1,1}). 
\end{align}
From the assumption in (\ref{ch11eq:82}), we know that action $a=2$ is optimal for $V_{\alpha,n-1}(s_{v_2+1,1}^{v_1+1,1})$. Thus, from (\ref{ch11eq:83}), we have
\begin{align}\label{ch11eq:84}
    & p q V_{\alpha,n\!-\!1}(s_1^{v_2\!+\!1};0) \!+\! (1\!-\!p) q V_{\alpha,n\!-\!1}(s_0^{v_2\!+\!1};0) \!+\! (1\!-\!p) (1\!-\!q)\nonumber\\&V_{\alpha,n-1} (s_{v_2+1,0}^{v_1+1,1};0) \!\geq\! (1\!-\! p (1\!-\!q)) V_{\alpha,n\!-\!1}(s_{v_2\!+\!1,1}^{v_1\!+\!1,1};2).
\end{align}
   Simplifying (\ref{ch11eq:84}), we have
\begin{align}\label{ch11eq:86}
    &(1-pq)V_{\alpha,n-2}(s_1^{v_2+2})\geq (1-p)qV_{\alpha,n-2}(s_0^{v_2+2})+p(1-q)\nonumber\\&V_{\alpha,n-2}(s_{v_2+2,1}^{v_1+2,1})+(1-p)(1-q)V_{\alpha,n-2}(s_{v_2+2,0}^{v_1+2,1}) \!+\!\frac{v_1\!-\!v_2}{\alpha p}.
\end{align}
From Lemma~\ref{ch11lemma:2} and Lemma~\ref{ch11lemma:ult}, we have
\begin{align}\label{ch11eq:87}
    V_{\alpha,n-2}(s_0^{v_2+2})\geq&V_{\alpha,n-2}(s_1^{v_2+2}),\\
    V_{\alpha,n-2}(s_{v_2+2,1}^{v_1+2,1})\geq&V_{\alpha,n-2}(s_1^{v_2+2}),\\
    V_{\alpha,n-2}(s_{v_2+2,0}^{v_1+2,1})\geq&V_{\alpha,n-2}(s_1^{v_2+2}).
\end{align}
From (\ref{ch11eq:86}) and (\ref{ch11eq:87}), we get 
\begin{align}
    \frac{(v_1-v_2)}{\alpha p} \leq 0,
\end{align}
which is a contradiction since $v_1>v_2$.

For general $\ell$, the preceding argument applies when $c=\ell-1$ and $v_1>v_2$, since a successful transmission under $a=2$ decodes the packet. Thus, (\ref{ch11eq:j86}) holds in this case. When $v_1=v_2$, (\ref{ch11eq:j86}) again follows directly from the proof of Lemma~\ref{ch11lemma:ult}. We now prove (\ref{ch11eq:j86}) for $c<\ell-1$ by mathematical induction on $n$. For $n=2$, (\ref{ch11eq:j86}) holds immediately. Now, we assume that the implication from (\ref{ch11eq:j85}) to (\ref{ch11eq:j86}) holds for every induction stage from $2$ to $n$, every $c$, and all admissible ages. Now, we assume that (\ref{ch11eq:j85}) holds at induction stage $n+1$, and we show that (\ref{ch11eq:j86}) holds as well for induction stage $n$. To prove by contradiction, we assume that at induction stage $n$, action $a=2$ is strictly optimal for state $s_{v_{2}+1,1}^{v_{1}+1,c}$. 

Now, note that
\begin{align}\label{ch11eq:j167}
    &\sum_{u\in\mathcal S}P_2(s_{v_2,1}^{v_1,c},u)V_{\alpha,n}(u;0)-V_{\alpha,n}(s_{v_2+1,1}^{v_1+1,c};2)\nonumber\\
    =&\alpha(1-p)p\big[q\big(V_{\alpha,n-1}(s_{v_2+2,1}^{v_1+2,c+1})-V_{\alpha,n-1}(s_{v_2+2,0}^{v_1+2,c+1})\big)\nonumber\\
    &+(1-q)\big(V_{\alpha,n-1}(s_{v_2+2,1}^{v_1+2,c})-V_{\alpha,n-1}(s_{v_2+2,0}^{v_1+2,c})\big)\big].
\end{align}
Thus, from Lemma~\ref{ch11lemma:ult}, we have
\begin{align}\label{ch11eq:j168}
    \sum_{u\in\mathcal{S}} P_{2}(s_{v_2,1}^{v_1,c},u) V_{\alpha,n}(u;0) \leq V_{\alpha,n}(s_{v_{2}+1,1}^{v_1+1,c};2). 
\end{align}

Now, we have 
\begin{align}
    V_{\alpha,n+1}(s_{v_2,1}^{v_1,c};0)\leq&V_{\alpha,n+1}(s_{v_2,1}^{v_1,c};2),\label{ch11eq:j169}\\
    =&v_1+\alpha\sum_{u\in\mathcal S}P_2(s_{v_2,1}^{v_1,c},u)V_{\alpha,n}(u),\\
    \leq&v_1+\alpha\sum_{u\in\mathcal S}P_2(s_{v_2,1}^{v_1,c},u)V_{\alpha,n}(u;0),\label{ch11eq:j171}\\
    \leq&v_1+\alpha V_{\alpha,n}(s_{v_2+1,1}^{v_1+1,c};2),\label{ch11eq:j172}\\
    =&v_1+\alpha V_{\alpha,n}(s_{v_2+1,1}^{v_1+1,c}),\label{ch11eq:j173}\\
    =&V_{\alpha,n+1}(s_{v_2,1}^{v_1,c};0).\label{ch11eq:j174}
\end{align}
Note that (\ref{ch11eq:j169}) follows from (\ref{ch11eq:j85}), (\ref{ch11eq:j172}) follows from (\ref{ch11eq:j168}), and (\ref{ch11eq:j173}) follows from our assumption that action $a=2$ is strictly optimal for state $s_{v_2+1,1}^{v_1+1,c}$ at induction stage $n$. From (\ref{ch11eq:j174}), it is evident that all inequalities from (\ref{ch11eq:j169})-(\ref{ch11eq:j174})  must hold with equality. In particular, (\ref{ch11eq:j171}) implies that action $a=0$ is optimal at induction stage $n$ in every state reached with positive probability after taking action $a=2$ from $s_{v_2,1}^{v_1,c}$. Since $pq>0$, we have
\begin{align}\label{ch11eq:j88}
    V_{\alpha,n}(s_{v_2+1,1}^{v_1+1,c+1};0)=&V_{\alpha,n}(s_{v_2+1,1}^{v_1+1,c+1}).
\end{align}

Thus, from (\ref{ch11eq:j88}), the induction hypothesis, and the fact that both actions $a=0$ and $a=1$ are optimal at induction stage $1$ for every state with a full battery, there exists an $i$ with $2\leq i\leq n$ such that action $a=0$ is optimal for state $s_{v_2+n-j+1,1}^{v_1+n-j+1,c+1}$ at each induction stage $j$ with $i\leq j\leq n$. At induction stage $i-1$, action $a=1$ is optimal for state $s_{v_2+n-i+2,1}^{v_1+n-i+2,c+1}$.

Starting from $s_{v_2+1,1}^{v_1+1,c}$ at induction step $n$, take action $a=0$ through step $i$ and take action $a=1$ for state $s_{v_2+n-i+2,1}^{v_1+n-i+2,c}$ at step $i-1$. Under this chain of actions, note that, until step $i-1$, the age of the monitor is the same for both the starting states $s_{v_2+1,1}^{v_1+1,c}$ and $s_{v_2+1,1}^{v_1+1,c+1}$. If $i\geq3$, the next-state distributions after taking action $a=1$ at step $i-1$ are the same for both starting states. If $i=2$, action $a=1$ is taken in the last slot, thus the continuation cost is zero for both starting states. Therefore,
\begin{align}\label{ch11eq:j89}
    V_{\alpha,n}(s_{v_2+1,1}^{v_1+1,c};0)\leq&V_{\alpha,n}(s_{v_2+1,1}^{v_1+1,c+1}),\\
    \leq&V_{\alpha,n}(s_{v_2+1,1}^{v_1+1,c}),\label{ch11eq:j179}\\
    \leq&V_{\alpha,n}(s_{v_2+1,1}^{v_1+1,c};0).
\end{align}
The inequality in (\ref{ch11eq:j179}) follows from (\ref{ch11eq:25}) at iteration $n$. Thus, $a=0$ is optimal for $V_{\alpha,n}(s_{v_2+1,1}^{v_1+1,c})$, which proves (\ref{ch11eq:j86}) at iteration $n$.
\end{Proof}
\subsection{Proof of Lemma~\ref{ch11lemma:6}}
\begin{Proof}
For simplicity of presentation, we give the proof for $\ell=2$ and $c=1$. We prove this lemma by mathematical induction. For $n=1$,
\begin{align}
    V_{\alpha,1}(s_{v_2,1}^{v_1,1};a) = V_{\alpha,1}(s_{v_2',1}^{v_1,1};a)= v_{1}, \quad a\in{\{0,1,2\}}.
\end{align}
Thus, this lemma holds for $n=1$. Now, we assume this lemma holds for all the induction stages, $2$ to $n$. We show the assertion from (\ref{ch11eq:89}) to (\ref{ch11eq:90}) for induction stage $(n+1)$ by contradiction. We fix $a\in\{0,1\}$ and assume that
\begin{align}\label{ch11eq:94}
    V_{\alpha,n+1} (s_{v_2,1}^{v_1,1};a) \leq V_{\alpha,n+1} (s_{v_2,1}^{v_1,1};2).  
\end{align}
However,
\begin{align}\label{ch11eq:95}
    V_{\alpha,n+1}(s_{v_2',1}^{v_1,1};2) < V_{\alpha,n+1} (s_{v_2',1}^{v_1,1};a).
\end{align}
Now, assume that $a=1$. From Observation~\ref{obs:1}, (\ref{ch11eq:94}), and Lemma~\ref{ch11lemma:2}, we have
\begin{align}
    V_{\alpha,n+1}(s_{v_2',1}^{v_1,1};1)\leq V_{\alpha,n+1}(s_{v_2',1}^{v_1,1};2).
\end{align}
This contradicts (\ref{ch11eq:95}). Now, assume that $a=0$. Then,
\begin{align}
    V_{\alpha,n+1}(s_{v_2,1}^{v_1,1}) &\leq V_{\alpha,n+1}(s_{v_2',1}^{v_1,1}),\label{ch11eq:96} \\ V_{\alpha,n+1}(s_{v_2,1}^{v_1,1};0) &\leq V_{\alpha,n+1}(s_{v_2',1}^{v_1,1};2)\label{ch11eq:97}, \\ V_{\alpha,n+1}(s_{v_2,1}^{v_1,1};0) &< V_{\alpha,n+1}(s_{v_2',1}^{v_1,1};0)\label{ch11eq:98}, \\ V_{\alpha,n}(s_{v_2+1,1}^{v_1+1,1}) &< V_{\alpha,n}(s_{v_2'+1,1}^{v_1+1,1})\label{ch11eq:99}, 
\end{align}
where (\ref{ch11eq:96}) follows from Lemma~\ref{ch11lemma:2}. From (\ref{ch11eq:94}) and Lemma~\ref{ch11lemma:2} we obtain (\ref{ch11eq:97}). Further, (\ref{ch11eq:98}) follows from (\ref{ch11eq:97}) and (\ref{ch11eq:95}). From (\ref{ch11eq:94}) for $a=0$ and Lemma~\ref{ch11lemma:5}, an optimal action for $V_{\alpha,n}(s_{v_2+1,1}^{v_1+1,1})$ can be chosen from $\{0,1\}$. Thus, from (\ref{ch11eq:91}) at induction stage $n$, we have
\begin{align}\label{ch11eq:j180}
    V_{\alpha,n}(s_{v_2+1,1}^{v_1+1,1})=&V_{\alpha,n}(s_{v_2'+1,1}^{v_1+1,1}).
\end{align}
This contradicts (\ref{ch11eq:99}). Also, whenever (\ref{ch11eq:94}) holds for $a=0$, (\ref{ch11eq:j180}) gives
\begin{align}\label{ch11eq:j181}
    V_{\alpha,n+1}(s_{v_2,1}^{v_1,1};0)=&V_{\alpha,n+1}(s_{v_2',1}^{v_1,1};0).
\end{align}
Now, we show that (\ref{ch11eq:91}) holds for induction stage $(n+1)$. We show this by contradiction. Let us assume that there exists a state $s_{v_2',1}^{v_1,1}$ such that $v_{2}'>v_{2}$ and
\begin{align}\label{ch11eq:101}
        V_{\alpha,n+1}(s_{v_2',1}^{v_1,1}) \neq V_{\alpha,n+1}(s_{v_2,1}^{v_1,1}).
\end{align}
From Lemma~\ref{ch11lemma:2}, we know that
\begin{align}
    V_{\alpha,n+1} (s_{v_2',1}^{v_1,1}) \geq V_{\alpha,n+1} (s_{v_2,1}^{v_1,1}).
\end{align}
Thus, from (\ref{ch11eq:101}), we have
\begin{align}\label{ch11eq:103}
    V_{\alpha,n+1}(s_{v_2',1}^{v_1,1}) > V_{\alpha,n+1}(s_{v_2,1}^{v_1,1}).
\end{align}
From (\ref{ch11eq:94}), we see that, for state $s_{v_2,1}^{v_1,1}$, either action $a=1$ or action $a=0$ is optimal, and from (\ref{ch11eq:90}) at induction stage $n+1$, an optimal action for state $s_{v_2',1}^{v_1,1}$ can be chosen from $\{0,1\}$. First, let us assume that $a=1$ is optimal for both states $s_{v_2,1}^{v_1,1}$ and $s_{v_2',1}^{v_1,1}$. From (\ref{ch11eq:103}), we have
\begin{align}\label{ch11eq:104}
    V_{\alpha,n+1}(s_{v_2',1}^{v_1,1};1) > V_{\alpha,n+1}(s_{v_2,1}^{v_1,1};1).
\end{align}
Thus, Observation~\ref{obs:1} contradicts (\ref{ch11eq:104}). Now, let us consider that $a=1$ is optimal for $s_{v_2,1}^{v_1,1}$ and $a=0$ is optimal for $s_{v_2',1}^{v_1,1}$. From (\ref{ch11eq:103}), we have
\begin{align}
    V_{\alpha,n+1}(s_{v_2',1}^{v_1,1};0) > V_{\alpha,n+1}(s_{v_2,1}^{v_1,1};1).
\end{align}
As $V_{\alpha,n+1}(s_{v_2',1}^{v_1,1};1)\geq V_{\alpha,n+1}(s_{v_2',1}^{v_1,1};0)$, we have
\begin{align}
    V_{\alpha,n+1}(s_{v_2',1}^{v_1,1};1) > V_{\alpha,n+1}(s_{v_2,1}^{v_1,1};1),
\end{align}
which contradicts Observation~\ref{obs:1}. Now, let us assume that $a=0$ is optimal for both states $s_{v_2,1}^{v_1,1}$ and $s_{v_2',1}^{v_1,1}$. From (\ref{ch11eq:103}), we have
\begin{align}
    V_{\alpha,n+1}(s_{v_2',1}^{v_1,1};0) &> V_{\alpha,n+1}(s_{v_2,1}^{v_1,1};0),\label{ch11eq:107} \\ V_{\alpha,n}(s_{v_2'+1,1}^{v_1+1,1}) &> V_{\alpha,n}(s_{v_2+1,1}^{v_1+1,1}),\label{ch11eq:108}
\end{align}
which contradicts (\ref{ch11eq:j180}). Finally, assume that $a=0$ is optimal for $s_{v_2,1}^{v_1,1}$ and $a=1$ is optimal for $s_{v_2',1}^{v_1,1}$. From (\ref{ch11eq:103}), we have
\begin{align}
    V_{\alpha,n+1}(s_{v_2',1}^{v_1,1};1) > V_{\alpha,n+1}(s_{v_2,1}^{v_1,1};0).
\end{align}
As $V_{\alpha,n+1}(s_{v_2',1}^{v_1,1};0)\geq V_{\alpha,n+1}(s_{v_2',1}^{v_1,1};1)$, we have
\begin{align}
    V_{\alpha,n+1}(s_{v_2',1}^{v_1,1};0) > V_{\alpha,n+1}(s_{v_2,1}^{v_1,1};0).
\end{align}
This contradicts (\ref{ch11eq:j181}). Thus, (\ref{ch11eq:103}) leads to a contradiction in all four cases, which proves (\ref{ch11eq:91}) at induction stage $n+1$. Moreover, from (\ref{ch11eq:j181}) for $a=0$, Observation~\ref{obs:1} for $a=1$, and (\ref{ch11eq:91}), if $a\in\{0,1\}$ is optimal for $V_{\alpha,n+1}(s_{v_2,1}^{v_1,1})$, then it is also optimal for $V_{\alpha,n+1}(s_{v_2',1}^{v_1,1})$. Now, we show that (\ref{ch11eq:92}) holds for induction step $(n+1)$, by contradiction. Let us assume that $a=1$ is optimal for $V_{\alpha,n+1}(s_{v_2,1}^{v_1,1})$. However, $a=1$ does not satisfy (\ref{ch11eq:92}). Thus, we have
\begin{align}
    V_{\alpha,n+1}(s_1^{v_1}) = V_{\alpha,n+1}(s_1^{v_1};0)<V_{\alpha,n+1}(s_1^{v_1};1).
\end{align}
From Lemma~\ref{ch11lemma:ult}, we have
\begin{align}\label{ch11eq:112}
    V_{\alpha,n+1}(s_1^{v_1}) = V_{\alpha,n+1}(s_{v_1,1}^{v_1,1}).
\end{align}
From the $(n+1)$th induction step of (\ref{ch11eq:91}) and (\ref{ch11eq:112}), we have
\begin{align}
    V_{\alpha,n+1}(s_1^{v_1}) = V_{\alpha,n+1}(s_{v_2,1}^{v_1,1}).
\end{align}
Thus,
\begin{align}
    V_{\alpha,n+1}(s_{v_2,1}^{v_1,1};1) < V_{\alpha,n+1}(s_1^{v_1};1),
\end{align}
which contradicts Observation~\ref{obs:1}. Now, assume that $a=0$ is optimal for $V_{\alpha,n+1}(s_{v_2,1}^{v_1,1})$. However, $a=0$ does not satisfy (\ref{ch11eq:92}). Thus,
\begin{align}\label{ch11eq:115}
    V_{\alpha,n+1}(s_1^{v_1}) = V_{\alpha,n+1}(s_1^{v_1};1) < V_{\alpha,n+1}(s_1^{v_1};0).
\end{align}
From Lemma~\ref{ch11lemma:2} and Lemma~\ref{ch11lemma:ult}, we have
\begin{align}
    V_{\alpha,n+1}(s_{v_2,1}^{v_1,1}) &\leq V_{\alpha,n+1}(s_1^{v_1}), \\ V_{\alpha,n+1}(s_{v_2,1}^{v_1,1};0) &< V_{\alpha,n+1}(s_1^{v_1};0),\\ V_{\alpha,n}(s_{v_2+1,1}^{v_1+1,1}) &< V_{\alpha,n}(s_1^{v_1+1}),
\end{align}
which contradicts the equality obtained from (\ref{ch11eq:j180}) with $v_2'=v_1$ and (\ref{ch11eq:24}) at induction stage $n$, which proves the $(n+1)$th induction step of (\ref{ch11eq:92}). For general $\ell$, the same argument applies for every $c\in\{0,\ldots,\ell-1\}$, since action $a=0$ preserves $c$ and the implication from (\ref{ch11eq:j85}) to (\ref{ch11eq:j86}) in Lemma~\ref{ch11lemma:5} holds for every $c$.
\end{Proof}
\section{Proof of Theorem~\ref{chn11nlemma:7}}\label{appen:chn11nlemma:7}
\begin{Proof}
Fix $0<\alpha<1$ and let $\pi_\alpha$ be a discounted cost optimal stationary policy that takes action $a=0$ whenever it is optimal. Let $s$ be a state with age of the monitor $v_1$ such that $\pi_\alpha(s)=1$. Thus,
\begin{align}\label{ch11eq:n118}
    V_{\alpha}(s;0)>V_{\alpha}(s;1).
\end{align}
If the sampler takes action $a=0$ in state $s$, the battery is full in the next slot. Taking action $a=1$ in that slot gives
\begin{align}\label{ch11eq:n121}
    V_\alpha(s;0)\leq&v_1+\alpha(v_1+1)\nonumber\\
    &+\alpha^2\sum_{c,d\in\{0,1\}}P_1(s,s_{1,d}^{v_1+1,c})V_\alpha(s_{1,d}^{v_1+2,c}).
\end{align}
Similarly,
\begin{align}\label{ch11eq:n122}
    V_\alpha(s;1)=&v_1+\alpha\sum_{c,d\in\{0,1\}}P_1(s,s_{1,d}^{v_1+1,c})V_\alpha(s_{1,d}^{v_1+1,c}).
\end{align}
Let us assume that $a=1$ is optimal for $V_\alpha(s_{1,1}^{v_1+1,1})$. Thus,
\begin{align}\label{ch11eq:n123}
    V_\alpha(s_{1,1}^{v_1+1,1};1)\leq&V_\alpha(s_{1,1}^{v_1+1,1};0).
\end{align}
From Observation~\ref{obs:1} and (\ref{ch11eq:n123}), we have
\begin{align}
    V_\alpha(s_{1,1}^{v_1+1,0};1)=&V_\alpha(s_{1,1}^{v_1+1,1};1),\\
    \leq&V_\alpha(s_{1,1}^{v_1+1,1};0),\\
    =&v_1+1+\alpha V_\alpha(s_{2,1}^{v_1+2,1}),\\
    \leq&v_1+1+\alpha V_\alpha(s_{2,1}^{v_1+2,0}),\label{ch11eq:j220}\\
    =&V_\alpha(s_{1,1}^{v_1+1,0};0),\label{ch11eq:j221}
\end{align}
where (\ref{ch11eq:j220}) follows from Lemma~\ref{ch11lemma:ult}.
From Lemma~\ref{ch11lemma:3} and (\ref{ch11eq:j221}), we see that action $a=1$ is also optimal for $V_\alpha(s_{1,1}^{v_1+1,0})$. After taking action $a=1$ in state $s$, the battery is full with probability $p$, in which case action $a=1$ is optimal in the next slot for both $c=0$ and $c=1$. With probability $1-p$, the battery is empty, and the sampler employs action $a=0$; thus, the packet has age $2$ in the third slot. Thus, from (\ref{ch11eq:n122}), we have
\begin{align}
    V_\alpha(s;1)=&v_1+\alpha(v_1+1)+\alpha^2\sum_{c,d\in\{0,1\}}P_1(s,s_{1,d}^{v_1+1,c})\nonumber\\
    &\ \ \big[pV_\alpha(s_{1,d}^{v_1+2,c})+(1-p)V_\alpha(s_{2,d}^{v_1+2,c})\big].
\end{align}
From (\ref{ch11eq:n118}) and (\ref{ch11eq:n121}), we obtain
\begin{align}
    0<& (1-p)\sum_{c,d\in\{0,1\}}P_1(s,s_{1,d}^{v_1+1,c})\big[V_\alpha(s_{1,d}^{v_1+2,c})\nonumber\\&-V_\alpha(s_{2,d}^{v_1+2,c})\big]\leq 0.\label{ch11eq:j223}
\end{align}
The last inequality in (\ref{ch11eq:j223}) follows from Lemma~\ref{ch11lemma:2}, which is a contradiction. Thus, whenever $\pi_\alpha(s)=1$, we have $\pi_\alpha(s_{1,1}^{v_1+1,1})\in\{0,2\}$.

Using the vanishing-discount argument of \cite{sennott1989average}, take a subsequence along which $\pi_\alpha$ converges pointwise to an optimal stationary policy $\pi$ as $\alpha\rightarrow 1$. If $\pi(s)=1$, then $\pi_\alpha(s)=1$ for all sufficiently large indices along this subsequence. Therefore, $\pi_\alpha(s_{1,1}^{v_1+1,1})\in\{0,2\}$ for those indices, and the same holds for $\pi(s_{1,1}^{v_1+1,1})$.
\end{Proof}
\section{Proof of Lemma~\ref{ch11lemma:7} and Proposition~\ref{ch11prop:left-optimal-action}}\label{appen:ch11lemma:7}
\subsection{Proof of Lemma~\ref{ch11lemma:7}}
\begin{Proof}
    We prove this lemma by mathematical induction. For $n=1$ and any feasible action $a$,
    \begin{align}
        \bar{V}_{\alpha,1}(s;a) = v_{1}.
    \end{align}
    Thus, $\bar{V}_{\alpha,1}(s) =v_{1}$, is a concave function of $v_{1}$. Now, we assume that $\bar{V}_{\alpha,n}(s)$ is a concave function of $v_{1}$. For simplicity of presentation, we show the induction step for $\ell=2$ and $c=d=1$, i.e., $s=s_{v_2,1}^{v_1,1}$. 
    Thus,
    \begin{align}
        &\!\!\!\!\bar{V}_{\alpha,n+1}(s;0) = v_{1} + \alpha \bar{V}_{\alpha,n}(s_{v_2+1,1}^{v_1+1,1}), \label{ch11eq:new123}\\
        & \!\!\!\!\bar{V}_{\alpha,n+1}(s;2) = v_{1} \!+\! \alpha \big(p q \bar{V}_{\alpha,n}(s_1^{v_2+1}) \!+\! (1-p) q \bar{V}_{\alpha,n}(s_0^{v_2+1}) \nonumber\\ &\!+\! p (1\!-\!q) \bar{V}_{\alpha,n}(s_{v_2\!+\!1,1}^{v_1\!+\!1,1}) \!+\! (1\!-\!p)(1\!-\!q) \bar{V}_{\alpha,n}(s_{v_2\!+\!1,0}^{v_1\!+\!1,1}) \big),\label{ch11eq:new124} \\ & \!\!\!\!\bar{V}_{\alpha,n+1}(s;1) = v_{1} \!+\! \alpha \Big(p q \bar{V}_{\alpha,n}(s_{1,1}^{v_1\!+\!1,1}) \!+\! (1\!-\!p) q \bar{V}_{\alpha,n}(s_{1,0}^{v_1\!+\!1,1})\nonumber\\& \!+\! p (1\!-\!q) \bar{V}_{\alpha,n}(s_{1,1}^{v_1\!+\!1,0}) \!+\! (1\!-\!p)(1\!-\!q)\bar{V}_{\alpha,n}(s_{1,0}^{v_1\!+\!1,0})\Big).\label{ch11eq:new125}
    \end{align}
    From the $n$th induction step and (\ref{ch11eq:new123}), (\ref{ch11eq:new124}) and (\ref{ch11eq:new125}), we say that $\bar{V}_{\alpha,n+1}(s;a)$ is a concave function of $v_{1}$, $a\in{\{0,1,2\}}$. Thus, $\bar{V}_{\alpha,n+1}(s)$ is a concave function of $v_{1}$. From (\ref{ch11eq:new134}), the pointwise limit $\bar{V}_{\alpha}$ is also concave in $v_1$.
\end{Proof}
\subsection{Proof of Proposition~\ref{ch11prop:left-optimal-action}}
\begin{Proof}
We prove the proposition for $s_{v_2,d}^{v_1,c}$. The same argument applies for $s_d^{v_1}$. We jointly prove by mathematical induction on $n$ that there exists $h>0$ such that one action is optimal for every $v_1'\in(v_1-h,v_1]$ and that, for all sufficiently small $h>0$,
\begin{align}
    \bar{V}_{\alpha,n}(s_{v_2,d}^{v_1-h,c})=&\bar{V}_{\alpha,n}(s_{v_2,d}^{v_1,c})-h\pdv{\bar{V}_{\alpha,n}(s_{v_2,d}^{v_1,c})^{-}}{v_1}.
\end{align}

For $n=1$, both statements follow immediately. Now, assume that both statements hold at induction stage $n$. From the induction hypothesis, we see that for every feasible $b$ and all sufficiently small $h>0$, the following holds,
\begin{align}\label{ch11eq:j182}
    \bar{V}_{\alpha,n+1}(s_{v_2,d}^{v_1,c};b)&-\bar{V}_{\alpha,n+1}(s_{v_2,d}^{v_1-h,c};b)\nonumber\\
    =&h\pdv{\bar{V}_{\alpha,n+1}(s_{v_2,d}^{v_1,c};b)^{-}}{v_1}.
\end{align} 
Now, suppose that there is no $h>0$ such that one action is optimal for every $v_1'\in(v_1-h,v_1]$. First, suppose that $b$ is the unique optimal action for $s_{v_2,d}^{v_1,c}$. Then, for every other feasible action $a$,
\begin{align}
    \bar{V}_{\alpha,n+1}(s_{v_2,d}^{v_1,c};b)<&\bar{V}_{\alpha,n+1}(s_{v_2,d}^{v_1,c};a).
\end{align}
Since $\bar{V}_{\alpha,n+1}(s_{v_2,d}^{v_1',c};b')$ is a concave function of $v_{1}'$, it is also a continuous function of $v_{1}'\in(v_{1}-\epsilon,v_1+\epsilon)$, $\epsilon>0$, for every feasible action $b'$. By continuity, for all sufficiently small $h>0$, we have
\begin{align}
    \bar{V}_{\alpha,n+1}(s_{v_2,d}^{v_1-h,c};b)<&\bar{V}_{\alpha,n+1}(s_{v_2,d}^{v_1-h,c};a),
\end{align}
which is a contradiction.

Now, suppose that at least two actions are optimal for $s_{v_2,d}^{v_1,c}$. Among these actions, choose $b$ with the largest left-sided derivative. By continuity, each action that has strictly larger discounted cost than $b$ at $v_1$ also has strictly larger discounted cost than $b$ at $v_1-h$ for all sufficiently small $h>0$. Thus, for sufficiently small $h>0$, any action that is strictly better than $b$ at $v_1-h$ must be optimal at $v_1$.

Under our assumption, there exist such an $h>0$ and a feasible action $a$, for which
\begin{align}
    \bar{V}_{\alpha,n+1}(s_{v_2,d}^{v_1-h,c};a)<&\bar{V}_{\alpha,n+1}(s_{v_2,d}^{v_1-h,c};b).
\end{align}
Since $a$ is also optimal at $v_1$, $\bar{V}_{\alpha,n+1}(s_{v_2,d}^{v_1,c};a)=\bar{V}_{\alpha,n+1}(s_{v_2,d}^{v_1,c};b)$. Thus, from (\ref{ch11eq:j182}) and the choice of $b$, we have
\begin{align}
    &\bar{V}_{\alpha,n+1}(s_{v_2,d}^{v_1-h,c};b)-\bar{V}_{\alpha,n+1}(s_{v_2,d}^{v_1-h,c};a)\nonumber\\
    &=-h\left[\pdv{\bar{V}_{\alpha,n\!+\!1}(s_{v_2,d}^{v_1,c};b)^{-}}{v_1}\!-\!\pdv{\bar{V}_{\alpha,n\!+\!1}(s_{v_2,d}^{v_1,c};a)^{-}}{v_1}\right],\\
    &\leq 0,
\end{align}
which is a contradiction. Thus, the first statement holds at induction stage $n+1$.

Now, let $b$ be optimal for every $v_1'\in(v_1-h_0,v_1]$ for some $h_0>0$. For all sufficiently small $h\in(0,h_0)$, from (\ref{ch11eq:j182}), we have
\begin{align}\label{ch11eq:j244}
     \bar{V}_{\alpha,n+1}(s_{v_2,d}^{v_1,c})&-\bar{V}_{\alpha,n+1}(s_{v_2,d}^{v_1-h,c})\nonumber\\
    =&h\pdv{\bar{V}_{\alpha,n+1}(s_{v_2,d}^{v_1,c};b)^{-}}{v_1}.
\end{align}
From the definition of left-sided derivative in (\ref{ch11eq:leftsided}), we get (\ref{ch11eq:j245}). Now, (\ref{ch11eq:j245}) and (\ref{ch11eq:j244}) prove the second statement at induction stage $n+1$.
\end{Proof}
\section{Proof of Theorem~\ref{chn11th:4}}\label{appen:chn11th:4}
\begin{Proof}
We prove (\ref{ch11eq:169})-(\ref{ch11eq:171}) together with mathematical induction on $n$. Note that, for $n=1$, for any state $s\in{\bar{\mathcal{S}}}$,
\begin{align}
    \pdv{\bar{V}_{\alpha,1}(s)^{-}} {v_{1}}=1. 
\end{align}
Now, we assume that (\ref{ch11eq:169})-(\ref{ch11eq:171}) hold for the $n$th induction step. First, we show that (\ref{ch11eq:169}) holds for the $(n+1)$th induction step. By Proposition~\ref{ch11prop:left-optimal-action}, we choose an action $a$ that is optimal for $s_{v_2,1}^{v_1',\ell-1}$ for every $v_1'\in(v_1-h,v_1]$, where we choose $h<v_1-v_2$. If $a\in\{0,1\}$, then by Lemma~\ref{ch11lemma:6}, the same action is optimal for $s_1^{v_1'}$ throughout this interval. If $a=2$, we use the proposition to select an action for $s_1^{v_1'}$ on a left interval ending at $v_1$. We apply (\ref{ch11eq:j245}) to the selected action in each state. First, suppose that the selected action for $s_{v_2,1}^{v_1,\ell-1}$ is $a=1$. Then,
\begin{align}\label{ch11eq:173}
   &\pdv{\bar{V}_{\alpha,n+1}(s_1^{v_1};1)^{-}} {v_{1}} \!=\! 1 \!+\! \alpha \Big(pq \pdv{\bar{V}_{\alpha,n}(s_{1,1}^{v_1+1,1})^{-}} {v_{1}} +(1-p) q \nonumber\\ & \pdv{\bar{V}_{\alpha,n}(s_{1,0}^{v_1+1,1})^{-}} {v_{1}} +p(1-q)\pdv{\bar{V}_{\alpha,n}(s_{1,1}^{v_1+1,0})^{-}} {v_{1}}+(1-p)\nonumber\\& (1-q)\pdv{\bar{V}_{\alpha,n}(s_{1,0}^{v_1+1,0})^{-}} {v_{1}}\Big)=\pdv{\bar{V}_{\alpha,n+1}(s_{v_2,1}^{v_1,\ell-1};1)^{-}} {v_{1}}.
\end{align}
Now, suppose that the selected action for $s_{v_2,1}^{v_1,\ell-1}$ is $a=0$. Then,
\begin{align}
    \pdv{\bar{V}_{\alpha,n+1}(s_{v_2,1}^{v_1,\ell-1};0)^{-}} {v_{1}}&= 1+ \alpha  \pdv{\bar{V}_{\alpha,n}(s_{v_2+1,1}^{v_1+1,\ell-1})^{-}} {v_{1}}, \label{ch11eq:174}\\\pdv{\bar{V}_{\alpha,n+1}(s_1^{v_1};0)^{-}} {v_{1}} &= 1+\alpha \pdv{\bar{V}_{\alpha,n}(s_1^{v_1+1})^{-}} {v_{1}}. \label{ch11eq:175}
\end{align}
Thus, from the $n$th induction step of (\ref{ch11eq:169}), (\ref{ch11eq:174}) and (\ref{ch11eq:175}), we have
\begin{align}\label{ch11eq:176}
    \pdv{\bar{V}_{\alpha,n+1}(s_{v_2,1}^{v_1,\ell-1};0)^{-}} {v_{1}}\leq\pdv{\bar{V}_{\alpha,n+1}(s_1^{v_1};0)^{-}} {v_{1}}.
\end{align}
Now, suppose that the selected action for $s_{v_2,1}^{v_1,\ell-1}$ is $a=2$. Thus,
\begin{align}\label{ch11eq:177}
    &\pdv{\bar{V}_{\alpha,n\!+\!1}(s_{v_2,1}^{v_1,\ell-1};2)^{-}} {v_{1}} \!=\! 1\!+\! \alpha\Big((1\!-\!q)(1\!-\!p) \nonumber\\&\pdv{\bar{V}_{\alpha,n}(s_{v_2+1,0}^{v_1+1,\ell-1})^{-}} {v_{1}}+(1-q) p \pdv{\bar{V}_{\alpha,n}(s_{v_2+1,1}^{v_1+1,\ell-1})^{-}} {v_{1}}\Big).
\end{align}
As for all $s\in{\bar{\mathcal{S}}}$, $\pdv{\bar{V}_{\alpha,n}({s})^{-}} {v_{1}}>0$, from the $n$th induction step of (\ref{ch11eq:169}) and (\ref{ch11eq:171}), and from (\ref{ch11eq:175}) and (\ref{ch11eq:177}), we say that
\begin{align}\label{ch11eq:178}
    \pdv{\bar{V}_{\alpha,n+1}(s_1^{v_1};0)^{-}} {v_{1}} \geq \pdv{\bar{V}_{\alpha,n+1}(s_{v_2,1}^{v_1,\ell-1};2)^{-}} {v_{1}}.
\end{align}
From (\ref{ch11eq:173}), (\ref{ch11eq:177}), and from the $n$th induction step of (\ref{ch11eq:169}) and (\ref{ch11eq:170}), we have
\begin{align}\label{ch11eq:179}
    \pdv{\bar{V}_{\alpha,n+1}(s_1^{v_1};1)^{-}} {v_{1}} \geq \pdv{\bar{V}_{\alpha,n+1}(s_{v_2,1}^{v_1,\ell-1};2)^{-}} {v_{1}}.
\end{align}
Thus, from (\ref{ch11eq:173}), (\ref{ch11eq:176}), (\ref{ch11eq:178}), (\ref{ch11eq:179}), and (\ref{ch11eq:j245}) for $s_{v_2,1}^{v_1,\ell-1}$ and $s_1^{v_1}$, we have the $(n+1)$th induction step of (\ref{ch11eq:169}). Now, we show that (\ref{ch11eq:170}) holds for the $(n+1)$th induction stage. Note that, only $a=0$ is feasible for both $s_0^{v_1}$ and $s_{v_2,0}^{v_1,\ell-1}$. Thus,
\begin{align}
    &\pdv{\bar{V}_{\alpha,n+1}(s_0^{v_1})^{-}} {v_{1}} = 1+ \alpha\Big( p\pdv{\bar{V}_{\alpha,n}(s_1^{v_1+1})^{-}} {v_{1}} \nonumber\\&+ (1-p) \pdv{\bar{V}_{\alpha,n}(s_0^{v_1+1})^{-}} {v_{1}}\Big),\label{ch11eq:180} \\ & \pdv{\bar{V}_{\alpha,n+1}(s_{v_2,0}^{v_1,\ell-1})^{-}} {v_{1}} = 1+\alpha\Big(p  \pdv{\bar{V}_{\alpha,n}(s_{v_2+1,1}^{v_1+1,\ell-1})^{-}} {v_{1}} \nonumber\\& + (1-p)  \pdv{\bar{V}_{\alpha,n}(s_{v_2+1,0}^{v_1+1,\ell-1})^{-}} {v_{1}}\Big).\label{ch11eq:181}
\end{align}
From (\ref{ch11eq:180}), (\ref{ch11eq:181}), and the $n$th induction step of (\ref{ch11eq:169}) and (\ref{ch11eq:170}), we have
\begin{align}
     \pdv{\bar{V}_{\alpha,n+1}(s_0^{v_1})^{-}} {v_{1}} \geq  \pdv{\bar{V}_{\alpha,n+1}(s_{v_2,0}^{v_1,\ell-1})^{-}} {v_{1}},
\end{align}
which proves the $(n+1)$th induction stage of (\ref{ch11eq:170}). Finally, we show that the relation in (\ref{ch11eq:171}) holds for $(n+1)$. From (\ref{ch11eq:173}), (\ref{ch11eq:181}), and from the $n$th induction step of (\ref{ch11eq:169}) and (\ref{ch11eq:170}), we have
\begin{align}\label{ch11eq:183}
    \pdv{\bar{V}_{\alpha,n+1}(s_1^{v_1};1)^{-}} {v_{1}} \geq (1-q) \pdv{\bar{V}_{\alpha,n+1}(s_{v_2,0}^{v_1,\ell-1})^{-}} {v_{1}}.
\end{align}
Similarly, from (\ref{ch11eq:175}), (\ref{ch11eq:181}), and the $n$th induction step of (\ref{ch11eq:169}) and (\ref{ch11eq:171}), we have
\begin{align}\label{ch11eq:184}
    \pdv{\bar{V}_{\alpha,n+1}(s_1^{v_1};0)^{-}} {v_{1}} \geq (1-q) \pdv{\bar{V}_{\alpha,n+1}(s_{v_2,0}^{v_1,\ell-1})^{-}} {v_{1}}.
\end{align}
Thus, from (\ref{ch11eq:183}), (\ref{ch11eq:184}), and (\ref{ch11eq:j245}) for $s_1^{v_1}$, we have (\ref{ch11eq:171}) for $(n+1)$.
\end{Proof}
\section{Proof of Theorem~\ref{ch11th:no-packet-threshold}}\label{appen:ch11th:no-packet-threshold}
\begin{Proof}
Consider a policy $\pi$ that transmits whenever the battery has energy. It samples a new packet until the first sub-packet is successfully transmitted, and then continues transmitting the remaining sub-packets of that packet until the monitor decodes it. Let $T_{\ell}$ be the number of slots until the first decoding under $\pi$ starting from $s_1^{v_1}$, including the slot in which decoding occurs. Thus,
\begin{align}\label{ch11eq:j274}
    \mathbb E[T_{\ell}]=&1+\frac{\ell-1}{p}+(1-q)\frac{\ell}{pq}=1+\frac{\ell-q}{pq}.
\end{align}

For a fixed slot $n$, $\pi$ makes at least as many transmission attempts by slot $n$ as any other policy using the same energy arrivals. Using the same channel outcomes on corresponding transmission attempts, $\pi$ reaches $\ell$ successful transmissions no later than any other policy. Thus, $T_{\ell}$ lower bounds the time to first decoding under any policy in this coupling.

Now, consider the two systems starting from $s_1^{v_1+1}$ and $s_1^{v_1}$ as in the proof of Theorem~\ref{ch11th:6}. The first system takes action $a=1$ in slot $1$ and takes an optimal action that minimizes (\ref{ch11eq:j268}) thereafter. The second system takes the same actions using the same energy arrivals and channel outcomes. Thus, similar to (\ref{ch11eq:j270}), we have
\begin{align}
    h^*(s_1^{v_1+1};1)-h^*(s_1^{v_1};1)&\geq\mathbb E[T_{\ell}].
\end{align}
If $a=1$ is optimal for $s_1^{v_1+1}$, then
\begin{align}\label{ch11eq:j277}
    h^*(s_1^{v_1};0)\!-\!h^*(s_1^{v_1};1)=&v_1\!-\!\lambda\!+\!h^*(s_1^{v_1+1};1)\!-\!h^*(s_1^{v_1};1),\\
    \geq&v_1-\lambda+\mathbb E[T_{\ell}].
\end{align}
Thus, starting from the age of the monitor for which $a=1$ is optimal by Theorem~\ref{ch11th:6}, backward induction gives that $a=1$ is optimal whenever $v_1+\mathbb E[T_{\ell}]\geq\lambda$.

Let $X_i$ be the length of the interval between the $i$th and the ($i+1$)th decodings under $\pi$, and let $Y_i$ be the age of the monitor at the beginning of this interval. Thus,
\begin{align}\label{ch11eq:j278}
    \mathbb E[X_i]=&\frac{\ell}{pq},\quad \mathbb E[X_i^2]=\frac{\ell(\ell+1-pq)}{(pq)^2},\nonumber\\
    \mathbb E[Y_i]=&1+\frac{\ell-1}{pq},\quad \mathbb P(Y_i=\ell)=(pq)^{\ell-1}.
\end{align}
Now, note that the age of the monitor and the interval length are i.i.d. across every even (odd) interval. Thus, employing the renewal reward theorem for even (odd) intervals, we get
\begin{align}
    \Delta^\pi(s_1^\ell)=&\mathbb E[Y_i]+\frac{\mathbb E[X_i^2]-\mathbb E[X_i]}{2\mathbb E[X_i]},\\
    =&\frac{3\ell-1}{2pq}.
\end{align}
Now, consider a policy $\pi'$ that chooses action $a=0$ at $s_1^\ell$ and follows $\pi$ in every other state. Let us denote the battery level at the beginning of decoding interval $i$ by $d_i$. Then, 
\begin{align}
    \mathbb P(Y_i=\ell,d_i=1)=p^\ell q^{\ell-1}.
\end{align}

If $Y_i=\ell$ and $d_i=1$, $\pi'$ idles for one slot in the $i$th interval. The battery remains full. Thus, for $j=1,\ldots,X_i$, we couple slot $j+1$ of interval $i$ under $\pi'$ with slot $j$ of interval $i$ under $\pi$, using the same channel outcomes and the same energy arrivals. Within interval $i$, sampling and decoding occur one slot later under $\pi'$, and interval $i+1$ begins in the same state under both policies. Under policy $\pi'$, the length of interval $i$ increases from $X_i$ to $X_i+1$, and the accumulated age of the monitor in that interval increases by
\begin{align}
     \sum_{j=0}^{X_i}(\ell+j)-\sum_{j=0}^{X_i-1}(\ell+j)=&\ell+X_i.
\end{align}

Given $Y_i=\ell$ and $d_i=1$, interval $i$ starts at $s_1^\ell$, hence $X_i$ has the distribution of $T_\ell$. Thus,
\begin{align}
    \mathbb E[\bm{1}_{\{Y_i=\ell,d_i=1\}}(\ell+X_i)]=p^\ell q^{\ell-1}\big(\ell+\mathbb E[T_\ell]\big).
\end{align}
Thus, the average age under policy $\pi'$ is 
\begin{align}
    \Delta^{\pi'}(s_1^\ell)=&\frac{\mathbb E[Y_iX_i+X_i(X_i-1)/2]+p^\ell q^{\ell-1}(\ell+\mathbb E[T_\ell])}{\mathbb E[X_i]+p^\ell q^{\ell-1}},\\
    =&\frac{\Delta^\pi(s_1^\ell)\mathbb E[X_i]+p^\ell q^{\ell-1}(\ell+\mathbb E[T_\ell])}{\mathbb E[X_i]+p^\ell q^{\ell-1}}.\label{ch11eq:j281}
\end{align}
Thus, from (\ref{ch11eq:j281}), (\ref{ch11eq:j278}), and (\ref{ch11eq:j274}), we have
\begin{align}
    \ell\!+\!1\!+\!\mathbb E[T_{\ell}]\!-\!\Delta^{\pi'}(s_1^\ell)\!=&\frac{(\ell\!+\!2) pq\!+\!\frac{p}{\ell}(pq)^{\ell\!+\!1}\!-\!q\!-\!\frac{\ell\!-\!1}{2}}{pq\left(1+\frac{p}{\ell}(pq)^\ell\right)},\\ \geq& 0.
\end{align}
Since $\lambda\leq\Delta^{\pi'}(s_1^\ell)$, for $v_{1}\geq \ell+1$, from (\ref{ch11eq:j277}), we see that  action $a=1$ is optimal for state $s_1^{v_1}$. Now, the smallest age of the monitor after decoding is $\ell$. Moreover, we have assumed that the initial state of the system is $s_{1}^\ell$. Thus, the states $s_{1}^{v_1}$, with $v_1<\ell$, are not reachable under any policy. Now, if action $a=1$ is optimal for $s_1^\ell$, we set $W=\ell$. Otherwise, we set $W=\ell+1$. Now, consider a policy that chooses action $a=0$ at $s_1^{v_1}$ for $v_1<W$ and chooses action $a=1$ at $s_1^{v_1}$ for $v_1\geq W$. From the above arguments, this threshold policy is optimal for $\Delta$.
\end{Proof}
\section{Proof of Theorem~\ref{ch11th:no-packet-threshold-ell2}}\label{appen:ch11th:no-packet-threshold-ell2}
\begin{Proof}
We define
\begin{align}
    U(v_1)=&p h^*(s_1^{v_1})+(1-p)h^*(s_0^{v_1}),\label{ch11eq:j282}\\
    L(v_1,v_2)=&U(v_1)-p h^*(s_{v_2,1}^{v_1,1})-(1-p)h^*(s_{v_2,0}^{v_1,1}).\label{ch11eq:j283}
\end{align}
From Lemma~\ref{ch11lemma:4}, (\ref{ch11eq:24}), Corollary~\ref{ch11corr:1}, (\ref{ch11eq:j267a}), we get
\begin{align}
    h^*(s_{v_2,d}^{v_1,0})=&h^*(s_d^{v_1}).\label{ch11eq:j284}
\end{align}
From Lemma~\ref{ch11lemma:ult} and (\ref{ch11eq:j267a}), $h^*(s_{v_2,d}^{v_1,c})$ is nonincreasing in $c$. Thus, from (\ref{ch11eq:j282}), (\ref{ch11eq:j283}) and (\ref{ch11eq:j284}), we have
\begin{align}
    L(v_1,v_2)\geq&0.\label{ch11eq:j285}
\end{align}
We integrate (\ref{ch11eq:169}) and (\ref{ch11eq:170}) over $[v_1,v_1+1]$ with $v_2=1$ and apply Remark~\ref{ch11rem}. Taking $n\to\infty$ using (\ref{ch11eq:new134}) and using (\ref{ch11eq:new135}), we obtain the corresponding inequalities for $V_\alpha(\cdot)$. Thus, from (\ref{ch11eq:j267a}), (\ref{ch11eq:j282}) and (\ref{ch11eq:j283}), we have
\begin{align}
    L(v_1+1,1)\geq&L(v_1,1),\quad v_1\geq2.\label{ch11eq:j286}
\end{align}
From the concavity of $\bar{V}_\alpha(\cdot)$ in Lemma~\ref{ch11lemma:7}, together with (\ref{ch11eq:new135}), (\ref{ch11eq:j267a}) and (\ref{ch11eq:j282}), we have
\begin{align}
    U(v_1+2)-U(v_1+1)\leq&U(v_1+1)-U(v_1).\label{ch11eq:j287}
\end{align}
Let action $a$ be optimal for state $s_{d}^{v_1+1}$. Then, from (\ref{ch11eq:j268}), we have
\begin{align}
    h^*(s_{d}^{v_1+1}) - h^*(s_{d}^{v_1}) &\geq   h^*(s_{d}^{v_1+1};a) - h^*(s_{d}^{v_1};a),\label{ch11eq:jj295} \\ &\geq 1,\label{ch11eq:jj296} 
\end{align}
where we get (\ref{ch11eq:jj296}) by expanding the right hand side of (\ref{ch11eq:jj295}) and using Lemma~\ref{ch11lemma:2} and (\ref{ch11eq:j267a}). Similarly, we can say that
\begin{align}\label{ch11eq:jj297}
    h^*(s_{v_2,d}^{v_1+1,c}) - h^*(s_{v_2,d}^{v_1,c}) \geq 1.
\end{align}
Now, from (\ref{ch11eq:j282}) and (\ref{ch11eq:j283}), and (\ref{ch11eq:jj296}) and (\ref{ch11eq:jj297}), we obtain
\begin{align}
    U(v_1+1)-U(v_1)\geq&1,\label{ch11eq:j288}\\
    L(v_1+1,v_2)-L(v_1,v_2)\leq&U(v_1+1)-U(v_1)-1.\label{ch11eq:j289}
\end{align}
Using (\ref{ch11eq:j267}), (\ref{ch11eq:j268}), (\ref{ch11eq:j282}), (\ref{ch11eq:j283}) and (\ref{ch11eq:j284}), we have
\begin{align}
    h^*(s_0^{v_1})+\lambda=&v_1+U(v_1+1),\label{ch11eq:j290}\\
    h^*(s_1^{v_1};0)=&v_1+h^*(s_1^{v_1+1}),\label{ch11eq:j291}\\
    h^*(s_1^{v_1};1)=&v_1+U(v_1+1)-qL(v_1+1,1).\label{ch11eq:j292}
\end{align}
Thus, whenever $a=1$ is optimal for $s_1^{v_1}$, from (\ref{ch11eq:j268}), (\ref{ch11eq:j282}), (\ref{ch11eq:j290}) and (\ref{ch11eq:j292}), we have
\begin{align}
    U(v_1)+\lambda=&v_1+U(v_1+1)-pqL(v_1+1,1).\label{ch11eq:j293}
\end{align}

From Theorem~\ref{ch11th:6}, there exists a finite $\hat{v}_1$ such that $a=1$ is optimal for every $s_1^{v_1}$ with $v_1\geq\hat{v}_1$. Suppose that $a=0$ is strictly optimal for some $s_1^{v_1}$ with $v_1\geq3$. Any such age is below $\hat{v}_1$, thus there are only finitely many such ages. Let $\tilde{v}_1$ be the largest of them. Thus, $a=1$ is optimal for every $s_1^{v_1}$ with $v_1>\tilde{v}_1$. In particular, applying (\ref{ch11eq:j268}) at $s_1^{\tilde{v}_1+1}$ gives $h^*(s_1^{\tilde{v}_1+1};1)=h^*(s_1^{\tilde{v}_1+1})+\lambda$. Thus, subtracting (\ref{ch11eq:j292}) from (\ref{ch11eq:j290}) at age of the monitor $\tilde v_1+1$, gives
\begin{align}
    h^*(s_0^{\tilde v_1+1})-h^*(s_1^{\tilde v_1+1})=&qL(\tilde v_1+2,1).\label{ch11eq:j294}
\end{align}
Since $h^*(s_1^{\tilde v_1};0)<h^*(s_1^{\tilde v_1};1)$, from (\ref{ch11eq:j291}) and (\ref{ch11eq:j292}), we have
\begin{align}
    qL(\tilde v_1+1,1)<&U(\tilde v_1+1)-h^*(s_1^{\tilde v_1+1}),\label{ch11eq:j295}\\
    =&(1-p)qL(\tilde v_1+2,1),\label{ch11eq:j296}
\end{align}
where (\ref{ch11eq:j296}) follows from (\ref{ch11eq:j282}) and (\ref{ch11eq:j294}). Now,
\begin{align}
    pL(\tilde v_1+2,1)<&L(\tilde v_1+2,1)-L(\tilde v_1+1,1),\label{ch11eq:j297}\\
    \leq&U(\tilde v_1+2)-U(\tilde v_1+1)-1,\label{ch11eq:j298}\\
    =&U(\tilde v_1+3)-U(\tilde v_1+2)-pq[L(\tilde v_1+3,1)\nonumber\\&-L(\tilde v_1+2,1)],\label{ch11eq:j299}\\
    \leq&U(\tilde v_1+3)-U(\tilde v_1+2),\label{ch11eq:j300}\\
    \leq&\frac{U(\tilde v_1+2)-U(2)}{v_1},\label{ch11eq:j301}
\end{align}
where (\ref{ch11eq:j297}) follows from (\ref{ch11eq:j295}) and (\ref{ch11eq:j296}), and (\ref{ch11eq:j298}) follows from (\ref{ch11eq:j289}). Since $a=1$ is optimal for both $s_1^{\tilde v_1+1}$ and $s_1^{\tilde v_1+2}$, subtracting (\ref{ch11eq:j293}) at age of the monitor $\tilde v_1+1$ from (\ref{ch11eq:j293}) at age of the monitor $\tilde v_1+2$ gives (\ref{ch11eq:j299}). Then, (\ref{ch11eq:j300}) follows from (\ref{ch11eq:j286}), and (\ref{ch11eq:j301}) follows from (\ref{ch11eq:j287}), since each of the $\tilde v_1$ increments from $U(2)$ to $U(\tilde v_1+2)$ is at least $U(\tilde v_1+3)-U(\tilde v_1+2)$.

From (\ref{ch11eq:j283}), we have
\begin{align}
    &\!\!\!\!U(\tilde{v}_1+1)-L(\tilde{v}_1+1,1)+\lambda\nonumber\\
    =&p\big[h^*(s_{1,1}^{\tilde{v}_1+1,1})+\lambda\big]+(1-p)\big[h^*(s_{1,0}^{\tilde{v}_1+1,1})+\lambda\big],\\
    \leq&p h^*(s_{1,1}^{\tilde{v}_1+1,1};2)+(1-p)h^*(s_{1,0}^{\tilde{v}_1+1,1};0),\label{ch11eq:j301a}\\
    =&p\big\{\tilde{v}_1+1+qU(2)+(1-q)[U(\tilde{v}_1+2)-L(\tilde{v}_1+2,2)]\big\}\nonumber\\
    &+(1-p)\big[\tilde{v}_1+1+U(\tilde{v}_1+2)-L(\tilde{v}_1+2,2)\big],\label{ch11eq:j301b}\\
    =&\tilde{v}_1+1+pqU(2)+(1-pq)[U(\tilde{v}_1+2)-L(\tilde{v}_1+2,2)],\label{ch11eq:j302}
\end{align}
where (\ref{ch11eq:j301a}) follows from (\ref{ch11eq:j268}). We get (\ref{ch11eq:j301b}) by expanding $h^*(s_{1,1}^{\tilde{v}_1+1,1};2)$ and $h^*(s_{1,0}^{\tilde{v}_1+1,1};0)$ using (\ref{ch11eq:j282}) and (\ref{ch11eq:j283}). Now, substituting (\ref{ch11eq:j293}) at age of the monitor $\tilde{v}_1+1$ into (\ref{ch11eq:j302}) and rearranging gives
\begin{align}
    L(\tilde{v}_1+1,1)\geq&pq[U(\tilde{v}_1+2)-U(2)]-pqL(\tilde{v}_1+2,1)\nonumber\\
    &+(1-pq)L(\tilde{v}_1+2,2).\label{ch11eq:j302a}
\end{align}
Thus,
\begin{align}
    &(1-p)L(\tilde{v}_1+2,1)>L(\tilde{v}_1+1,1)\label{ch11eq:j303}\\
    &\geq pq[U(\tilde{v}_1+2)-U(2)]-pqL(\tilde{v}_1+2,1),\label{ch11eq:j304}
\end{align}
where (\ref{ch11eq:j303}) follows from (\ref{ch11eq:j296}), and (\ref{ch11eq:j304}) follows from (\ref{ch11eq:j302a}) and $L(\tilde{v}_1+2,2)\geq0$ in (\ref{ch11eq:j285}).

From (\ref{ch11eq:j288}), we have $U(\tilde v_1+2)>U(2)$. Combining (\ref{ch11eq:j297})-(\ref{ch11eq:j301}) with (\ref{ch11eq:j303}) and (\ref{ch11eq:j304}), gives
\begin{align}
    \frac{p^2q}{pq+1-p}<&\frac{1}{\tilde v_1}.\label{ch11eq:j305}
\end{align}
Since $\tilde v_1\geq3$, from (\ref{ch11eq:j305}), we have
\begin{align}
    pq(3p-1)<1-p,
\end{align}
which contradicts the condition of the theorem. Thus, $a=1$ is optimal for every $s_1^{v_1}$ with $v_1\geq3$.

If $a=1$ is optimal for $s_1^2$, we choose $W=2$. Otherwise, we choose $W=3$. Now, consider a policy that chooses action $a=0$ at $s_1^{v_1}$ for $v_1<W$, and chooses action $a=1$ at $s_1^{v_1}$ for $v_1\geq W$. From the above arguments and the closing arguments of Theorem~\ref{ch11th:no-packet-threshold}, we observe that this threshold policy is optimal for $\Delta$.
\end{Proof}

\bibliographystyle{unsrt}
\bibliography{references}
\end{document}